\documentclass[a4paper,14pt]{article}
\usepackage[a4paper,margin=1in]{geometry}
\usepackage{caption}
\usepackage{subcaption}
\usepackage{epsfig, graphicx, subfloat, float}
\usepackage{latexsym}
\usepackage{cite}
\usepackage{amssymb}
\usepackage{latexsym}
\usepackage{mathrsfs}
\usepackage{amsmath}
\usepackage{epstopdf}
\usepackage{authblk}
\usepackage{color}
\usepackage{float}
\usepackage[usenames]{xcolor}
\graphicspath{Image/}
\begin{document}
\title{On Gravitational Baryogenesis in regularized 4D Einstein-Gauss-Bonnet Gravity}
\author[1]{R. Darabi \footnote{roshanak.darabi@ut.ac.ir}}
\author[1]{ H. Mohseni Sadjadi\footnote{mohsenisad@ut.ac.ir}}
\author[2]{P. Goodarzi \footnote{parviz.goodarzi@abru.ac.ir}}
\affil[1]{ Department of Physics, University of Tehran, Tehran, Iran}
\affil[2]{Department of Physics, Faculty of Basic Sciences, Ayatollah Boroujerdi University, Boroujerd, Iran}
\maketitle
\begin{abstract}
We study gravitational baryogenesis in regularized four dimensional Einstein-Gauss-Bonnet (4D EGB) cosmology with an interacting two-fluid system. Unlike in General Relativity, the nonlinear modified Friedmann equations allow the Ricci scalar to evolve during radiation domination, providing a nonzero source for baryon asymmetry, while the fluid interaction adds a further contribution through the time-dependent effective equation of state. We derive analytical expressions for the baryon to entropy ratio in weak and strong coupling regimes during scalar field and radiation domination, and use a smooth equation of state parametrization to model the reheating transition between them. Numerical analysis identifies parameter regions yielding observationally relevant baryon asymmetry in all regimes, consistent with the reheating results, and shows that the Gauss-Bonnet coupling must lie in a suitable range. Regularized 4D EGB cosmology with interacting fluids thus provides a viable framework for gravitational baryogenesis throughout reheating.
\end{abstract}

\section{Introduction}

Cosmological observations, most notably the anisotropy spectrum of the cosmic microwave background (CMB) and the primordial abundance of light elements from Big Bang nucleosynthesis (BBN), consistently reveal a net asymmetry between baryons and antibaryons, quantified by the baryon-to-entropy ratio $n_b/s \sim 10^{-10}$ \cite{Kolb1990}. Under the standard Sakharov conditions, generating such an asymmetry dynamically requires baryon number violation, $C$ and $CP$ violation, and a departure from thermal equilibrium \cite{Sakharov:1967dj}. The Standard Model of particle physics cannot adequately account for the observed baryon asymmetry of the Universe. This has motivated a wide range of beyond-Standard-Model scenarios, among which gravitational baryogenesis \cite{Davoudiasl2004} stands out for its minimality: it requires only a $CP$ violating coupling between the baryon current and the derivative of the Ricci scalar $R$. In an expanding universe, it is the time derivative of the Ricci  scalar, $\dot{R}$, that drives a net baryon asymmetry even in thermal equilibrium \cite{gb1,gb2,gb3,gb4,gb5,gb6,Sadjadi2007,Man}. The success of this mechanism depends on generating an appropriate  $\dot{R}$ at the epoch when baryon interactions freeze out. In standard General Relativity, the time derivative of the Ricci scalar, $\dot R$, vanishes during the ideal radiation-dominated era, in which the trace of the energy-momentum tensor is zero. Consequently, gravitational baryogenesis is suppressed in this limit. A natural way to overcome this limitation is to investigate gravitational baryogenesis in modified theories of gravity that incorporate higher-order curvature corrections. Gravitational baryogenesis has been studied in several such frameworks \cite{Lambiase2006,sad1,mod1,mod2,mod3,mod4,mod5,mod6,mod7,mod8,mod9,mod10,mod11,mod12,mod13,mod14,mod15,mod16}.

In this work, we consider a regularized 4D EGB framework in which the resulting field equations can be formulated as a scalar–tensor theory belonging to the Horndeski class. This formulation provides a consistent framework with second-order equations of motion for the metric and scalar fields \cite{Glavan2020,Hennigar2020,Fernandes2020,Lu2020,Kobayashi2020}. In this theory, the Friedmann dynamics are modified by the presence of nonlinear corrections proportional to $H^4$ ($H$ is the Hubble parameter) corrections that generate a non-vanishing $\dot{R}$, which does not rely on the trace of the energy-momentum tensor, and it is active even during pure radiation domination era. Note that the Friedmann equations in regularized 4D EGB are completely different from $F(\mathcal{G})$ model \cite{mod6}. In $F(\mathcal{G})$ or $F(\mathcal{G},\phi)$ model (where $\phi$ is a scalar field), if we set $F(\mathcal{G},\phi)\propto \mathcal{G}$, then the Gauss-Bonnet term ($\mathcal{G}$), which is a total derivative, does not contribute in the Friedmann equations \cite{sad3}.
To connect this mechanism to the realistic early universe, we consider a non-constant effective equation of state, which arises naturally whenever the cosmic medium is not a single perfect fluid. A physically well-motivated example is the post-inflationary reheating epoch, where the universe is composed of an oscillating inflaton condensate and a thermalized radiation bath produced by its decay. The energy transfer between these components drives the effective equation of state from a matter-like value toward a radiation-like value, generating a time-varying effective equation of state.

The paper is organized as follows. In Sec. II, we review the regularized 4D EGB theory and derive the modified Friedmann equations. In Sec. III, we set up the gravitational baryogenesis mechanism and derive the general expression for $\dot{R}$ in terms of the Hubble parameter and the effective equation of state. In Sec. IV, we introduce the general framework for a non-constant effective equation of state and its realization in the inflaton–radiation model. In Sec. V, we analyze the baryon asymmetry in the scalar-field-dominated reheating epoch and the radiation-dominated era, considering both the strong Gauss-Bonnet coupling and weak Gauss-Bonnet coupling regimes. In Sec. VI, we present the smooth reheating transition and the numerical analysis. Finally, in Sec. VII, we discuss our results and conclude.
Throughout, we use natural units with $c=\hbar=k_B=1$ and adopt the metric signature $(-,+,+,+)$.

\section{Regularized Einstein-Gauss-Bonnet gravity in four dimensions}

To investigate the cosmological implications of the regularized EGB theory, one may start from the higher-dimensional action introduced in~\cite{Hennigar2020,Zanoletti2024}
\begin{equation}\label{eq:regegb-action-D}
S_{GB}=\frac{1}{16\pi G_D}\left[\int d^D x \sqrt{-g}\,R+\frac{\alpha}{D-4}\left(\int d^D x \sqrt{-\tilde g}\,\tilde{\mathcal{G}}
-\int d^D x \sqrt{-g}\,\mathcal{G}\right)\right]+S_m,
\end{equation}
where $G_D$ is the $D$-dimensional gravitational constant, $\alpha$ denotes the Gauss--Bonnet coupling parameter, and $S_m$ is the matter action. The conformally related metric is defined by
\begin{equation}
\tilde g_{\mu\nu} = e^{\phi} g_{\mu\nu},
\end{equation}
with $\phi$ representing the scalar degree of freedom generated by the regularization procedure. Here, $\mathcal{G}$ and $\tilde{\mathcal{G}}$ denote the Gauss--Bonnet invariants computed from $g_{\mu\nu}$ and $\tilde g_{\mu\nu}$, respectively.

In the limit $D \to 4$, the above construction yields an effective four-dimensional scalar--tensor theory belonging to the Horndeski class~\cite{Hennigar2020,Fernandes2020,Lu2020,Kobayashi2020,Zanoletti2024}. The corresponding action can be written as
\begin{equation}\label{eq:regegb-action-4D}
S_{GB}=\frac{1}{16\pi G_4}\int d^4x \sqrt{-g}\,\Big[R+\alpha \big(\phi \mathcal{G}+4G^{\mu\nu}\nabla_\mu\phi\nabla_\nu\phi
-4(\nabla\phi)^2\Box\phi+2(\nabla\phi)^4\big)\Big]+S_m.
\end{equation}
This regularized four-dimensional EGB model provides a nontrivial modification of general relativity while preserving second-order field equations for the metric and scalar sector~\cite{Kobayashi2020}.

The variation of the action~\eqref{eq:regegb-action-D} with respect to the metric tensor yields the modified gravitational field equations~\cite{Fernandes2020,Hennigar2020}
\begin{equation}\label{eq:regegb-field}
\frac{1}{M_P^2}T_{\mu\nu}=G_{\mu\nu}+\alpha\,\mathcal{H}_{\mu\nu},
\end{equation}
where $M_P$ is the reduced Planck mass, $M_P=\frac{1}{8\pi G_4}=2.435\times10^{18}\,\mathrm{GeV}$, and $T_{\mu\nu}$ is the energy--momentum tensor of matter, and $\mathcal{H}_{\mu\nu}$ collects the additional contributions induced by the Gauss--Bonnet sector and its coupling to the scalar field, and
\begin{align}
\mathcal{H}_{\mu\nu}={}&-2R\left[(\nabla_\mu\phi)(\nabla_\nu\phi)+\nabla_\mu\nabla_\nu\phi\right]
+8R^\beta{}_{(\mu}\nabla_{\nu)}\nabla_\beta\phi+8R^\beta{}_{(\mu}(\nabla_{\nu)}\phi\nabla_\beta\phi)
\nonumber\\&-2G_{\mu\nu}\left[(\nabla\phi)^2+2\Box\phi\right]-4\left[(\nabla_\mu\phi)(\nabla_\nu\phi)+\nabla_\nu\nabla_\mu\phi\right]\Box\phi
\nonumber\\
&-\left[g_{\mu\nu}(\nabla\phi)^2-4(\nabla_\mu\phi)(\nabla_\nu\phi)\right](\nabla\phi)^2
+8(\nabla_{(\mu}\phi)(\nabla_{\nu)}\nabla_\beta\phi)\nabla^\beta\phi
\nonumber\\
&-4g_{\mu\nu}R^{\beta\sigma}\!\left[\nabla_\beta\nabla_\sigma\phi+(\nabla_\beta\phi)(\nabla_\sigma\phi)\right]
+2g_{\mu\nu}(\Box\phi)^2
-2g_{\mu\nu}(\nabla_\beta\nabla_\sigma\phi)(\nabla^\beta\nabla^\sigma\phi)
\nonumber\\
&+4g_{\mu\nu}(\nabla^\beta\phi)(\nabla^\sigma\phi)(\nabla_\beta\nabla_\sigma\phi)
+4(\nabla_\beta\nabla_\nu\phi)(\nabla^\beta\nabla_\mu\phi)
+4R_{\mu\beta\nu\sigma}\!\left[(\nabla^\beta\phi)(\nabla^\sigma\phi)+\nabla^\sigma\nabla^\beta\phi\right].
\end{align}
This tensor encodes the full higher-curvature correction to the Einstein equations. In the limit $\alpha\to 0$, the standard Einstein equations of general relativity are recovered.

Variation of the action with respect to the scalar field $\phi$ gives the scalar equation of motion,
\begin{align}\label{eq:regegb-scalar}
&8\nabla_\nu\nabla_\mu \phi\,\nabla^\nu\nabla^\mu \phi+16\nabla^\mu \phi\nabla^\nu \phi\nabla_\nu \phi\nabla_\mu \phi
-8(\Box \phi)^2+8(\nabla \phi)^2\Box\phi\nonumber\\
&\qquad+8R^{\mu\nu}\nabla_\mu \phi \nabla_\nu \phi+8G^{\mu\nu}\nabla_\nu \nabla_\mu \phi
=\mathcal{G}.
\end{align}
Equation~\eqref{eq:regegb-scalar} shows that the scalar field is sourced directly by the Gauss--Bonnet invariant, confirming the dynamical role of $\phi$ in the regularized theory.

To investigate the cosmological behavior of the model, we assume a spatially flat Friedmann--Lemaître--Robertson--Walker (FLRW) spacetime,

\begin{equation}
ds^2=-dt^2+a^2(t)\left(dr^2+r^2d\Omega^2\right),
\end{equation}

where $a(t)$ is the cosmic scale factor. The matter content of the Universe is described by a perfect fluid with energy--momentum tensor

\begin{equation}
T_{\mu\nu}=(\rho+P)u_\mu u_\nu+Pg_{\mu\nu},
\end{equation}

where $\rho$ and $P$ correspond to the energy density and thermodynamic pressure, respectively.

For the FLRW metric, the Hubble parameter is defined as $H=\frac{\dot a}{a}$,
with the dot representing differentiation with respect to cosmic time $t$.
Substituting the FLRW metric into the field equations leads to the generalized Friedmann equation~\cite{Zanoletti2024}
\begin{equation}
\alpha\left(-\dot{\phi}^4+4H\dot{\phi}^3-6H^2\dot{\phi}^2+4H^3\dot{\phi}\right)+H^2=\frac{\rho}{3M_P^2}.
\end{equation}

The scalar field equation becomes
\begin{equation}
\left(a\ddot{\phi}+\dot a \dot\phi-\ddot a\right)\left(a^2\dot\phi^2-2a\dot a \dot\phi+\dot a^2\right)=0 .
\end{equation}

One branch of solutions is obtained from
$a\ddot{\phi}+\dot a \dot\phi-\ddot a=0,$ which after integration yields
\begin{equation}
\dot{\phi}=H+\frac{C}{a},
\end{equation}
where $C$ is an integration constant.

Inserting this solution into the cosmological equations gives
\begin{equation}
\alpha H^4+H^2=\frac{\rho}{3M_P^2}+\alpha\frac{C^4}{a^4}.
\label{eq:Friedmann_EGB}
\end{equation}
The acceleration equation takes the form
\begin{equation}
3\alpha H^4+4\alpha H^2\dot H+3H^2+2\dot H=-\frac{P}{M_P^2}-\alpha\frac{C^4}{a^4}.
\end{equation}
Combining the above relations, we finally obtain
\begin{equation}
\dot H(1+2\alpha H^2)=-\frac{\rho+P}{2M_P^2}-\frac{2\alpha C^4}{a^4}.
\end{equation}

The additional term proportional to $(a^{-4}$ behaves exactly like a radiation component and is therefore interpreted as an effective dark radiation contribution, $\rho_{dr}=3\alpha M_P^2\frac{C^4}{a^4}$ \cite{Zanoletti2024}. In what follows, we restrict our attention to the branch with $C=0$, for which the additional dark-radiation contribution vanishes.

\section{Gravitational baryogenesis}

The generation of the observed baryon asymmetry relies on an effective
coupling between the gravitational sector and the baryonic current that
explicitly violates $CP$~\cite{Davoudiasl2004}. The simplest interaction of this kind is obtained
by contracting the gradient of the Ricci scalar with the baryon-number
current $J^{\mu}$~\cite{Davoudiasl2004},

\begin{equation}
S_{\mathrm{int}}=\frac{\varepsilon}{M_{\star}^{2}}\int d^{4}x\,\sqrt{-g}\;(\partial_{\mu}R)\,J^{\mu},
\label{int}
\end{equation}
where $M_{\star}$ sets the characteristic energy scale of the effective
theory, while the dimensionless factor $\varepsilon=\pm1$ merely fixes the
overall sign of the coupling. For a spatially homogeneous background, the
Ricci scalar depends only on cosmic time, $R=R(t)$, so that the only
nonvanishing component of $\partial_{\mu}R$ is its time component. Since
the zeroth component of the baryonic current measures the difference
between the baryon and antibaryon number densities, Eq.~\eqref{int} reduces to

\begin{equation}
\frac{1}{M_{\star}^{2}}\,(\partial_{\mu}R)\,J^{\mu}=\frac{\dot R}{M_{\star}^{2}}\left(n_{B}-n_{\bar B}\right),
\end{equation}
in which $n_{B}$ and $n_{\bar B}$ denote the baryon and antibaryon number
densities, respectively.

The physical consequence of this coupling is that the energy levels of
baryons and antibaryons are no longer degenerate~\cite{Davoudiasl2004}. A nonvanishing
$\dot R$ shifts the energy of a baryon by $2\varepsilon\dot R/M_{\star}^{2}$
with respect to the corresponding antibaryon, so that the interaction
\eqref{int} breaks $CPT$ dynamically. This symmetry breaking can be encoded in an
effective chemical potential~\cite{Davoudiasl2004},
\begin{equation}
\mu_{B}=-\mu_{\bar B}=-\varepsilon\,\frac{\dot R}{M_{\star}^{2}}.
\end{equation}
As a result, even if the universe starts from a baryon-symmetric state,
thermal equilibrium with this chemical potential supports a nonzero net
baryon-number density~\cite{Davoudiasl2004,Kolb1990},
\begin{equation}
n_{b}=n_{B}-n_{\bar B}=\frac{g_{b}T^{3}}{6\pi^{2}}\left[\pi^{2}\frac{\mu_{B}}{T}+\left(\frac{\mu_{B}}{T}\right)^{3}\right],
\end{equation}
where $g_{b}\sim\mathcal O(1)$ counts the internal degrees of freedom of the
baryons.To confront this asymmetry with observations, it is convenient to normalize
it by the entropy density of the relativistic plasma~\cite{Kolb1990},
\begin{equation}
s=\frac{2\pi^{2}}{45}\,g_{*s}T^{3},
\end{equation}
with $g_{*s}\simeq 106$ the total number of relativistic degrees of freedom
contributing to the entropy. For a relativistic plasma in thermal equilibrium, we take
$g_{*s} = g_{*}$, where $g_{*}$ denotes the total effective number
of relativistic degrees of freedom. As the Universe expands and cools, baryon-number-violating interactions eventually fall out of equilibrium at the decoupling temperature $T_D$. Subsequently, the generated asymmetry is preserved, provided that no other processes significantly wash it out. In the regime $T\gg m_{b}$, where $m_{b}$ is the baryon
mass, and $T\gg |\mu_{B}|$, the ratio $n_{b}/s$ at the decoupling temperature
takes the form~\cite{Davoudiasl2004}
\begin{equation}\label{8}
\frac{n_{b}}{s}\simeq-\frac{15\varepsilon\ g_{b}}{4\pi^{2}g_{*}}\,\left.\frac{\dot R}{M_{\star}^{2}T}\right|_{T_{D}}.
\end{equation}
This expression shows that the magnitude of the asymmetry is directly
controlled by the value of $\dot R$ at the moment the violating processes
freeze out. For a spatially flat FLRW background, the Ricci scalar is given in terms of
the Hubble parameter by
\begin{equation}\label{0}
R=6\left(\dot H+2H^{2}\right).
\end{equation}
Combining this expression with the modified Friedmann equations, namely
\begin{equation}\label{1}
H^{2}+\alpha H^{4}=\frac{\rho}{3M_{P}^{2}},
\end{equation}
and
\begin{equation}\label{2}
\dot H\left(1+2\alpha H^{2}\right)=-\frac{\rho(1+\omega)}{2M_{P}^{2}},
\end{equation}
which characterize the regularized 4D Einstein--Gauss--Bonnet framework~\cite{Hennigar2020,Zanoletti2024}, one can eliminate $\dot H$ and $\rho$ in favor of $H^{2}$ and $\omega$.
Indeed, substituting Eq.~(\ref{1},\ref{2} )  into Eq.~(\ref{0}) yields
\begin{equation}
R=\frac{3H^{2}\left[1-3\omega+\alpha H^{2}(5-3\omega)\right]}{1+2\alpha H^{2}}.
\end{equation}
Hence, the final result for $\dot R$ expressed in terms of $H$ is
\begin{equation}
\begin{aligned}
\dot R={}&
-\frac{3H\rho(1+\omega)}
{M_{P}^{2}\left(1+2\alpha H^{2}\right)^{3}}
\left[1-3\omega+2\alpha H^{2}(5-3\omega)(1+\alpha H^{2})\right]\\
&-\frac{9H^{2}(1+\alpha H^{2})}
{1+2\alpha H^{2}}\,\dot\omega .
\label{4}
\end{aligned}
\end{equation}
Next, we discuss the origin of the $B$-violating interaction that is required in any baryogenesis scenario.
To keep the discussion model-independent, we assume that the baryon number violating processes are induced
by an effective operator $\mathcal{O}_B$ of mass dimension $4+n$ \cite{Davoudiasl2004,Kolb1990},
where $n > 0$ measures how far the operator is from being renormalizable.
Such an operator generates baryon-number violating interactions suppressed by a mass scale $M_B$, so that
the corresponding interaction rate scales as \cite{Davoudiasl2004}
\begin{equation}
\Gamma_{B} \sim \frac{T^{2n+1}}{M_B^{\,2n}} .
\label{eq:Gamma_B}
\end{equation}
At very high temperatures, the rate $\Gamma_B$ is larger than the Hubble expansion rate $H$, and thus
baryon-number violating interactions remain in thermal equilibrium. As the Universe expands and cools down,
the temperature drops and the interaction rate decreases faster than the Hubble rate. Eventually, at some
temperature $T \simeq T_D$, the rate falls below the Hubble expansion rate
\begin{equation}
\Gamma_{B}(T_D) \simeq H(T_D),
\label{eq:freeze_out}
\end{equation}
marking the decoupling of $B$-violating processes. For temperatures $T < T_D$, the reaction rate becomes
too small to maintain thermal equilibrium, and baryon-number violating interactions effectively freeze out.

This decoupling temperature $T_D$ plays a central role in gravitational baryogenesis, since the baryon
asymmetry produced by the CP-violating interaction is evaluated at the moment when baryon-number
violating processes go out of equilibrium.

\section{Interacting Two-Fluid System}

We consider a spatially flat universe filled with two perfect-fluid
components, denoted by $d$ and $m$, with energy densities
$\rho_d$ and $\rho_m$, respectively. Their pressures are assumed to
satisfy the barotropic equations of state
\begin{equation}
P_d=\omega_d\rho_d,\qquad P_m=\omega_m\rho_m,
\end{equation}
where $\omega_d$ and $\omega_m$ may, in general, be time-dependent.The two components are allowed to exchange energy. This interaction is described by the phenomenological source function $Q$, which is widely
adopted in cosmological two-fluid dynamics~\cite{Wang:2016lxa,Chimento:2003ie,Sadjadi2006}:
\begin{equation}
Q=\Gamma\rho_d,
\label{eq:interaction_Q}
\end{equation}
where $\Gamma$ denotes the interaction rate. With the sign convention
adopted here, $Q>0$ corresponds to an energy transfer from the
$m$-component to the $d$-component. Accordingly, the separate
continuity equations take the form
\begin{align}
\dot{\rho}_d+3H(1+\omega_d)\rho_d&=Q,
\label{eq:continuity_d}\\
\dot{\rho}_m+3H(1+\omega_m)\rho_m&=-Q.
\label{eq:continuity_m}
\end{align}
Although the individual fluids are not separately conserved, adding
Eqs.~\eqref{eq:continuity_d} and \eqref{eq:continuity_m} shows that the
total energy density remains conserved. Defining the total density and pressure as
\begin{equation}
\rho=\rho_d+\rho_m,
\qquad
P=P_d+P_m=\omega\rho,
\end{equation}
one obtains
\begin{equation}
\dot{\rho}+3H(1+\omega)\rho=0.
\label{eq:total_continuity}
\end{equation}

To characterize the relative abundance of the two fluids, we introduce the density ratio~\cite{Chimento:2003ie,w-1}
\begin{equation}
r\equiv\frac{\rho_m}{\rho_d}.
\label{eq:r_definition}
\end{equation}
The effective equation-of-state parameter of the total cosmic fluid can
then be expressed as
\begin{equation}
\omega=
\frac{\omega_d+r\omega_m}{1+r}.
\label{eq:effective_eos}
\end{equation}
Using Eqs.~\eqref{eq:interaction_Q}--\eqref{eq:r_definition}, the evolution
of the density ratio is found to be
\begin{equation}
\dot r=-\Gamma(1+r)+3Hr(\omega_d-\omega_m).
\label{eq:r_evolution}
\end{equation}
Finally, differentiating Eq.~\eqref{eq:effective_eos} with respect to
cosmic time and employing Eq.~\eqref{eq:r_evolution}, one obtains
\begin{equation}
\dot{\omega}=\frac{\dot{\omega}_d+r\dot{\omega}_m}{1+r}-\Gamma(\omega_m-\omega_d)-\frac{3Hr(\omega_m-\omega_d)^2}{(1+r)^2}.
\label{eq:omega_dot}
\end{equation}
The first term in Eq.~\eqref{eq:omega_dot} arises from the explicit
time dependence of $\omega_d$ and $\omega_m$. The second term encodes
the contribution of the interaction $Q$, whereas the last term is due to
the different equations of state of the two components. Hence, even when
$\Gamma=0$ and both $\omega_d$ and $\omega_m$ are constant,
the effective parameter $\omega$ can still evolve in time provided that
$\omega_d\neq\omega_m$~\cite{Sadjadi2007}.

In regularized 4D Einstein--Gauss--Bonnet (4D EGB) cosmology~\cite{Hennigar2020,Fernandes2020}, the modified Friedmann equation dictates the background dynamics. Taking the time derivative of the Ricci scalar Eq.~\eqref{0} and employing the continuity relation \eqref{eq:total_continuity} alongside Eq.~\eqref{eq:omega_dot} (which plays a crucial role in the mechanism of gravitational baryogenesis~\cite{Davoudiasl2004}), the final form of $\dot{R}$ can be obtained in terms of the energy density and interaction parameter:
\begin{equation}
\begin{aligned}
\dot{R}={}&-\frac{3\rho(1+\omega)}{M_P^2\kappa^3}\sqrt{\frac{\kappa-1}{2\alpha}}\left[
1-3\omega+\frac{2\alpha\rho}{3M_P^2}(5-3\omega)\right]\\[4pt]&-\frac{3\rho}{M_P^2\kappa}
\left[\frac{\dot{\omega}_d+r\dot{\omega}_m}{1+r}-\Gamma(\omega_m-\omega_d)-\frac{3Hr(\omega_m-\omega_d)^2}{(1+r)^2}\right],
\end{aligned}
\label{eq:Rdot_density}
\end{equation}
where
\begin{equation}
\kappa =\sqrt{1+\frac{4\alpha\rho}{3M_P^2}}.
\end{equation}
Substituting the effective equation-of-state parameter Eq.~\eqref{eq:effective_eos}
into Eq.~\eqref{eq:Rdot_density}, and using the evolution equation for $\dot{\omega}$ given in Eq.~\eqref{eq:omega_dot}, the time derivative of the Ricci scalar can be written explicitly in terms of the individual parameters $\omega_d$ and $\omega_m$:
\begin{equation}
\begin{aligned}
\dot{R}={}&-\frac{3\rho\left[(1+\omega_d)+r(1+\omega_m)\right]}
{M_P^2\kappa^3(1+r)^2}\sqrt{\frac{\kappa-1}{2\alpha}}\\[4pt]&\times
\left[(1-3\omega_d) + r(1-3\omega_m)+\frac{2\alpha\rho}{3M_P^2}\Big( (5-3\omega_d) + r(5-3\omega_m) \Big)
\right]\\[6pt]&-\frac{3\rho}{M_P^2\kappa(1+r)}\left[\dot{\omega}_d+r\dot{\omega}_m-\Gamma(1+r)(\omega_m-\omega_d)
-\frac{3Hr(\omega_m-\omega_d)^2}{1+r}\right].
\end{aligned}
\label{eq:Rdot_interacting_fluids}
\end{equation}

To provide a physical realization of this interacting framework, we consider a two-fluid system consisting of a decaying homogeneous scalar-field condensate, denoted by the subscript $\phi$, and a thermalized relativistic radiation bath (denoted by subscript $r$). In the post-inflationary era, the scaler field undergoes rapid coherent oscillations around the minimum of a quadratic effective potential, which yields a vanishing cycle-averaged pressure and consequently a dust-like equation-of-state parameter, $\omega_\phi \approx 0$. Conversely, the ultra-relativistic decay products constitute a radiation fluid characterized by $\omega_r = 1/3$. The perturbative decay of the scalar field into relativistic Standard Model particles provides a continuous energy-transfer mechanism, characterized by the decay width $\Gamma_\phi$. Within our dynamical formulation, this physical correspondence is established through the identifications:
\begin{equation}
\rho_d \to \rho_\phi, \qquad \rho_m \to \rho_r, \qquad \omega_d \to \omega_\phi \approx 0, \qquad \omega_m \to \omega_r = \frac{1}{3},
\end{equation}
along with the interaction parameter mapping $\Gamma = -\Gamma_\phi$. In the subsequent subsection, we employ this two-fluid configuration to investigate the scalar-field-dominated era and analyze the resulting gravitational baryogenesis in the presence of Gauss--Bonnet corrections.  Consequently, the coupled continuity equations take the form:
\begin{align}
\dot{\rho}_{\phi} + 3H\rho_{\phi} &= -\Gamma_\phi \rho_{\phi}, \label{eq:rho_phi_reheating} \\
\dot{\rho}_{r} + 4H\rho_{r} &= \Gamma_\phi \rho_{\phi}. \label{eq:rho_r_reheating}
\end{align}

Defining the energy density ratio as $r \equiv \rho_r / \rho_\phi$, the effective equation-of-state parameter of the total cosmic fluid given in Eq.~\eqref{eq:effective_eos} reads
\begin{equation}
\omega = \frac{r}{3(1+r)}.
\label{eq:omega_reheating}
\end{equation}
Crucially, substituting the reheating parameters into the general evolution equation~\eqref{eq:omega_dot}, the time derivative of the effective equation of state is explicitly given by
\begin{equation}
\dot{\omega} = \frac{\Gamma_\phi}{3(1+r)} - \frac{H r}{3(1+r)^2}.
\label{eq:omega_dot_reheating}
\end{equation}

\subsection{Baryogenesis in the Scalar-Field Dominated Era of Reheating}

During the early-to-intermediate stages of reheating where the scalar field dominates the background ($\rho \simeq \rho_\phi$ and $r = \rho_r/\rho_\phi \ll 1$), Eq.~\eqref{eq:omega_dot_reheating} reveals a fundamental physical feature: even when the background is nearly matter-dominated ($\omega \approx 0$), the interaction term produces a persistent, non-vanishing contribution $\dot{\omega} \simeq \frac{1}{3}\Gamma_\phi$.

Taking into account both the background expansion and the energy transfer driven by $\Gamma_\phi$, Eq.~\eqref{eq:Rdot_density} yields the leading-order expression for $\dot{R}$:
\begin{equation}
\dot{R} \simeq -\frac{3\rho_\phi}{M_P^2 \kappa^3} \sqrt{\frac{\kappa-1}{2\alpha}} \left( 1 + \frac{10\alpha\rho_\phi}{3M_P^2} \right) - \frac{\Gamma_\phi \rho_\phi}{M_P^2 \kappa},
\label{eq:Rdot_reheating_final}
\end{equation}
where $\kappa = \sqrt{1 + 4\alpha\rho_\phi / 3M_P^2}$. Here, the second term in Eq.~\eqref{eq:Rdot_reheating_final} originates entirely from the two-fluid interaction ($\dot{\omega} \neq 0$), highlighting the direct impact of the reheating dynamics on the spacetime curvature.

\begin{itemize}

\item \textbf{Weak Gauss-Bonnet correction (weak coupling) regime ($\alpha H^2 \ll 1$):}

During the perturbative reheating epoch where the decay width is much smaller than the Hubble expansion rate ($\Gamma_\phi \ll H$), the scalar field energy density is primarily governed by the cosmic expansion, $\dot{\rho}_\phi + 3H\rho_\phi \simeq 0$, which immediately establishes the standard matter-like scaling:
\begin{equation}
\rho_\phi(a) = \rho_\phi(a_{\text{RD}}) \left( \frac{a_{\text{RD}}}{a} \right)^3,
\label{eq:rho_phi_a}
\end{equation}
where $a_{\text{RD}}$ denotes the scale factor at the end of the reheating era.
Expanding the modified Friedmann equation~\eqref{eq:Friedmann_EGB} to first order in the coupling parameter $\alpha$, the reciprocal Hubble expansion rate is given by
\begin{equation}
\frac{1}{H} \simeq \left( \frac{\rho_\phi}{3 M_P^2} \right)^{-1/2} \left( 1 + \frac{\alpha \rho_\phi}{6 M_P^2} \right) + \mathcal{O}(\alpha^2).
\label{eq:inv_H_weak}
\end{equation}
Integrating the radiation production equation $d(a^4 \rho_r)/da = (\Gamma_\phi/H) a^3 \rho_\phi$ with the modified expansion rate~\eqref{eq:inv_H_weak} leads to
\begin{equation}
\rho_r(a) \simeq \rho_{\text{RD}} \left( \frac{a_{\text{RD}}}{a} \right)^{3/2} \left[ 1 - \frac{5 \alpha \rho_{\text{RD}}}{6 M_P^2} \left( \frac{a_{\text{RD}}}{a} \right)^3 \right].
\label{eq:rho_r_a_weak}
\end{equation}
Using the thermal relation
\begin{equation}
 \rho_r(T) = \frac{\pi^2 g_*}{30} T^4
\label{eq:rho_radiation_T}
\end{equation}
and inverting the scale-factor dependence perturbatively, the scaler field energy density as a function of the plasma temperature is explicitly obtained as
\begin{equation}
\rho_\phi(T) \simeq \frac{\pi^2 g_*}{30} \frac{T^8}{T_{\text{RD}}^4} \left[ 1 + \frac{\alpha \pi^2 g_* T_{\text{RD}}^4}{18 M_P^2} \left( \frac{T}{T_{\text{RD}}} \right)^8 \right],
\label{eq:rhophi_T_weak_regime}
\end{equation}
where $T_{\text{RD}}$ is the reheating temperature defined at the end of reheating ($H(T_{\text{RD}}) \simeq \Gamma_\phi$). Equation~\eqref{eq:rhophi_T_weak_regime} reveals that in the weak Gauss–Bonnet correction regime, the dominant scaling agrees with the standard general-relativistic behavior $\rho_\phi \propto T^8$ \cite{Davoudiasl2004}, while the Gauss--Bonnet curvature correction induces an amplification proportional to $\alpha T^{16} / T_{\text{RD}}^4$.

In the weak Gauss–Bonnet correction  limit ($\frac{4\alpha\rho_\phi}{3M_P^2} \ll 1$), expanding Eq.~\eqref{eq:Rdot_reheating_final} to first order in $\alpha$ gives
\begin{equation}
\dot{R} \simeq -\frac{\sqrt{3}\rho_\phi^{3/2}}{M_P^3} \left( 1 + \frac{7\alpha\rho_\phi}{6M_P^2} \right) - \frac{\Gamma_\phi \rho_\phi}{M_P^2} \left( 1 - \frac{2\alpha\rho_\phi}{3M_P^2} \right) + \mathcal{O}(\alpha^2).
\label{eq:Rdot_weak_reheat}
\end{equation}
Evaluating $\dot{R}$ at the decoupling temperature $T_D$ and substituting into the gravitational baryogenesis formula Eq.~\eqref{8}, the net baryon asymmetry is analytically determined as
\begin{align}\label{eq:nb_s_weak_final}
\frac{n_b}{s} \simeq & \,\,  \frac{\pi g_b \sqrt{g_*}}{8\sqrt{10}\, M_\star^2 M_P^3}\, T_{\text{RD}}^5 \left( \frac{T_D}{T_{\text{RD}}} \right)^{11} \left[ 1 + \frac{11 \alpha \pi^2 g_* T_{\text{RD}}^4}{90 M_P^2} \left( \frac{T_D}{T_{\text{RD}}} \right)^8 \right] \nonumber \\
& +  \frac{g_b \Gamma_\phi}{8 M_\star^2 M_P^2}\, T_{\text{RD}}^3 \left( \frac{T_D}{T_{\text{RD}}} \right)^{7} \left[ 1 + \frac{\alpha \pi^2 g_* T_{\text{RD}}^4}{30 M_P^2} \left( \frac{T_D}{T_{\text{RD}}} \right)^8 \right].
\end{align}

During the subsequent oscillatory stage, the continuous entropy injection from the decaying scalar field dilutes the generated baryon asymmetry. This effect is quantified by the entropy dilution factor, defined as
\begin{equation}
\mathcal{D}_{\text{weak}}  \equiv \frac{S(T_{\text{RD}})}{S(T_D)} = \left( \frac{T_{\text{RD}}}{T_D} \right)^3 \left( \frac{a_{\text{RD}}}{a_D} \right)^3 = \left( \frac{T_{\text{RD}}}{T_D} \right)^3 \frac{\rho_\phi(T_D)}{\rho_\phi(T_{\text{RD}})}.
\label{eq:dilution_weak}
\end{equation}
At leading order in the weak Gauss–Bonnet correction  regime, substituting the scaling relation $\rho_\phi(T) \propto T^8/T_{\text{RD}}^4$ yields the standard dilution factor $\mathcal{D}_{\text{weak}} \simeq (T_D/T_{\text{RD}})^5$. Consequently, the final observable baryon-to-entropy ratio evaluated at the end of reheating, $(n_b/s)_{\text{obs}} = \mathcal{D}^{-1} (n_b/s)$, is obtained as
\begin{align}\label{eq:nb_s_weak_diluted}
\left( \frac{n_b}{s} \right)_{\text{obs}} \simeq & \,\,  \frac{\pi g_b \sqrt{g_*}}{8\sqrt{10}\, M_\star^2 M_P^3}\, T_{\text{RD}}^5 \left( \frac{T_D}{T_{\text{RD}}} \right)^{6} \left[ 1 + \frac{\alpha \pi^2 g_* T_{\text{RD}}^4}{15 M_P^2} \left( \frac{T_D}{T_{\text{RD}}} \right)^8 \right] \nonumber \\
& +  \frac{g_b \Gamma_\phi}{8 M_\star^2 M_P^2}\, T_{\text{RD}}^3 \left( \frac{T_D}{T_{\text{RD}}} \right)^{2} \left[ 1 - \frac{\alpha \pi^2 g_* T_{\text{RD}}^4}{45 M_P^2} \left( \frac{T_D}{T_{\text{RD}}} \right)^8 \right].
\end{align}

The decoupling temperature $T_D$ is obtained from the freeze-out condition Eq.~\eqref{eq:freeze_out}. Using the weak Gauss–Bonnet correction  expansion of the Hubble parameter
\begin{equation}\label{eq:H_s_weak_diluted}
H(T) \simeq \sqrt{\frac{\pi^2 g_*}{90}} \frac{T^4}{M_P T_{\text{RD}}^2} \left[ 1 + \frac{\alpha \pi^2 g_*}{45 M_P^2} \frac{T^8}{T_{\text{RD}}^4} \right],
\end{equation}
we find
\begin{equation}\label{eq:TD_s_weak_diluted}
T_D \simeq T_{D,0} \left[ 1 + \frac{\alpha \pi^2 g_*}{45(2n-3) M_P^2} \frac{T_{D,0}^8}{T_{\text{RD}}^4} \right],
\end{equation}
with the standard GR decoupling temperature given by
\begin{equation}
T_{D,0} \equiv \left( \sqrt{\frac{\pi^2 g_*}{90}} \frac{M_B^{2n}}{M_P T_{\text{RD}}^2} \right)^{\frac{1}{2n-3}}.
\end{equation}

\item \textbf{Gauss-Bonnet-dominated (strong coupling) regime ($\alpha H^2 \gg 1$):}

In the strong Gauss--Bonnet regime ($\alpha H^2 \gg 1$), the modified Friedmann constraint simplifies to $\alpha H^4 \simeq \frac{\rho_\phi}{3M_P^2}$, dictating that the Hubble parameter scales as $H(a) \propto \rho_\phi^{1/4} \propto a^{-3/4}$.

The continuous decay of the scalar field sources the relativistic radiation bath via the coupled continuity equation\eqref {eq:rho_r_reheating}. Transforming the cosmic time derivative into the scale factor via $\dot{\rho} = H a \frac{d\rho}{da}$, the differential evolution of the radiation component takes the form:
\begin{equation}
\frac{d\rho_r}{da} + \frac{4}{a}\rho_r = \frac{\Gamma_\phi \rho_\phi}{H a} \propto a^{-13/4}.
\label{eq:rho_r_diff}
\end{equation}
Integrating Eq.~\eqref{eq:rho_r_diff} with the integrating factor $a^4$, and neglecting the negligible initial radiation density, yields the dynamical scaling of the radiation bath:
\begin{equation}
\rho_r(a) = \rho_r(a_{\text{RD}}) \left( \frac{a_{\text{RD}}}{a} \right)^{9/4}.
\label{eq:rho_r_a}
\end{equation}
Since the produced radiation rapidly thermalizes, its energy density is related to the temperature through Eq.~\eqref{eq:rho_radiation_T}. Combining this relation with Eq.~\eqref{eq:rho_r_a} yields a direct relation between the scale factor and the cosmic temperature:
\begin{equation}
T(a) \propto a^{-9/16} \implies \frac{a_{\text{RD}}}{a} = \left( \frac{T}{T_{\text{RD}}} \right)^{16/9}.
\label{eq:a_T_relation}
\end{equation}
By substituting the scale-factor ratio~\eqref{eq:a_T_relation} into the scalar field background evolution~\eqref{eq:rho_phi_a} and matching the boundary condition at the completion of reheating ($\rho_\phi(a_{\text{RD}}) \simeq \rho_r(a_{\text{RD}}) = \frac{\pi^2 g_*}{30} T_{\text{RD}}^4$), the inflaton energy density is explicitly determined as a function of temperature:
\begin{equation}
\rho_\phi(T) = \frac{\pi^2 g_*}{30} T_{\text{RD}}^{-4/3} \, T^{16/3}.
\label{eq:rho_phi_T_final}
\end{equation}

In this  limit ($\kappa \gg 1$), the general expression for $\dot{R}$ in Eq.~\eqref{eq:Rdot_reheating_final} asymptotically simplifies to
\begin{equation}
\dot{R} \simeq -\frac{15 \cdot 3^{1/4}}{4 \alpha^{3/4} M_P^{3/2}} \rho_\phi^{3/4} - \frac{\sqrt{3}\Gamma_\phi}{2\sqrt{\alpha}M_P} \rho_\phi^{1/2}.
\label{eq:Rdot_high_energy_rho}
\end{equation}
Substituting the thermal scalar field density~\eqref{eq:rho_phi_T_final} into Eq.~\eqref{eq:Rdot_high_energy_rho}, the thermal profile of $\dot{R}$ is obtained as
\begin{equation}
\dot{R}(T) \simeq -\frac{15 \cdot 3^{1/4}}{4 \alpha^{3/4} M_P^{3/2}} \left(\frac{\pi^2 g_*}{30}\right)^{3/4} \frac{T^4}{T_{\text{RD}}} - \frac{\sqrt{3}\Gamma_\phi}{2\sqrt{\alpha}M_P} \left(\frac{\pi^2 g_*}{30}\right)^{1/2} \frac{T^{8/3}}{T_{\text{RD}}^{2/3}}.
\label{eq:Rdot_T}
\end{equation}
Evaluating Eq.~\eqref{eq:Rdot_T} at the decoupling temperature $T_D$ and using the master baryogenesis formula~\eqref{8}, the generated baryon-to-entropy ratio at freeze-out is analytically expressed as
\begin{equation}
\left(\frac{n_b}{s}\right) \simeq  \frac{15 g_b}{4\pi^2 g_* M_\star^2} \left[ \frac{15 \cdot 3^{1/4}}{4 \alpha^{3/4} M_P^{3/2}} \left(\frac{\pi^2 g_*}{30}\right)^{3/4} \frac{T_D^3}{T_{\text{RD}}} + \frac{\sqrt{3}\Gamma_\phi}{2\sqrt{\alpha}M_P} \left(\frac{\pi^2 g_*}{30}\right)^{1/2} \frac{T_D^{5/3}}{T_{\text{RD}}^{2/3}} \right].
\label{eq:baryon_asymmetry_final}
\end{equation}

As the Universe subsequently evolves toward the end of reheating, the continuous entropy production due to the decay of the scalar field dilutes the frozen-in baryon asymmetry. Substituting the  relation~\eqref{eq:rho_phi_T_final} into the general definition of the entropy dilution factor~\eqref{eq:dilution_weak}, we obtain a significantly milder dilution law compared to the standard GR scenario:
\begin{equation}
\mathcal{D}_{\text{strong}} \simeq \left( \frac{T_{\text{RD}}}{T_D} \right)^3 \left( \frac{T_D}{T_{\text{RD}}} \right)^{16/3} = \left( \frac{T_D}{T_{\text{RD}}} \right)^{7/3}.
\label{eq:dilution_strong}
\end{equation}
Consequently, taking into account the entropy dilution factor via $(n_b/s)_{\text{obs}} = \mathcal{D}_{\text{strong}}^{-1} (n_b/s)$, the final observable baryon asymmetry emerges as
\begin{equation}
\left( \frac{n_b}{s} \right)_{\text{obs}} \simeq  \frac{15 g_b}{4\pi^2 g_* M_\star^2} \left[ \frac{15 \cdot 3^{1/4}}{4 \alpha^{3/4} M_P^{3/2}} \left(\frac{\pi^2 g_*}{30}\right)^{3/4} T_{\text{RD}}^2 \left( \frac{T_D}{T_{\text{RD}}} \right)^{2/3} + \frac{\sqrt{3}\Gamma_\phi}{2\sqrt{\alpha}M_P} \left(\frac{\pi^2 g_*}{30}\right)^{1/2} T_{\text{RD}} \left( \frac{T_D}{T_{\text{RD}}} \right)^{-2/3} \right].
\label{eq:baryon_asymmetry_strong_obs}
\end{equation}

Finally, the decoupling temperature $T_D$ is determined from the freeze-out condition . Using the Hubble parameter in this regime
\begin{equation}\label{eq:H-s_strong_obs}
H(T) \simeq (\pi^2 g_* / 90 \alpha M_P^2)^{1/4} T^{4/3} / T_{\text{RD}}^{1/3},
\end{equation}
 the decoupling temperature is explicitly found to be
\begin{equation}
T_D \simeq \left( \frac{\pi^2 g_*}{90 \alpha M_P^2} \right)^{\frac{3}{4(6n-1)}} \frac{M_B^{\frac{6n}{6n-1}}}{T_{\text{RD}}^{\frac{1}{6n-1}}}.
\label{eq:TD_strong_reheating_final}
\end{equation}

\end{itemize}

\subsection{Baryogenesis in the Radiation-Dominated Era}

As the reheating process approaches completion, the scalar-field component becomes increasingly subdominant compared to radiation. Consequently, the Universe approaches a radiation-dominated  epoch ($r\equiv\rho_r/\rho_\phi\gg1$), during which the effective equation-of-state parameter approaches $\omega\simeq1/3$ and its time derivative tends to zero.

In standard General Relativity, the trace of the energy-momentum tensor vanishes for an ideal radiation fluid ($1-3\omega=0$), resulting in a vanishing Ricci scalar ($R=0$) and, consequently, $\dot{R}=0$. Consequently, gravitational baryogenesis is suppressed in the idealized, purely radiation-dominated regime of General Relativity. In contrast, within the regularized $4D$ EGB framework, higher-order geometric corrections generate a non-vanishing Ricci scalar derivative directly from the radiation energy density, even when $\omega=1/3$:
\begin{equation}
\dot{R} \simeq -\frac{32\alpha \rho_r^2}{3 M_P^4 \kappa^3} \sqrt{\frac{\kappa-1}{2\alpha}},
\label{eq:Rdot_pure_radiation}
\end{equation}
where $\kappa=\sqrt{1+\frac{4\alpha\rho_r}{3M_P^2}}$ denotes the modified-gravity factor, which depends solely on the radiation energy density.

Equation~\eqref{eq:Rdot_pure_radiation} demonstrates that gravitational baryogenesis can occur naturally during the radiation-dominated era in $4D$ EGB cosmology, as the Gauss--Bonnet curvature corrections give rise to a non-vanishing $\dot{R}$ even in the absence of a trace anomaly\cite{Davoudiasl2004}.

Substituting Eq.~\eqref{eq:rho_radiation_T} into Eq.~\eqref{eq:Rdot_pure_radiation}, the time derivative of the Ricci scalar as an explicit function of temperature reads:
\begin{equation}
\dot{R}(T) \simeq -\frac{32\alpha}{3 M_{\mathrm{P}}^4 \kappa^3(T)} \left( \frac{\pi^2 g_*}{30} \right)^2 T^8 \sqrt{\frac{\kappa(T) - 1}{2\alpha}},
\label{eq:Rdot_T_exact}
\end{equation}
with the $\kappa$ temperature-dependent factor:
\begin{equation}
\kappa(T) = \sqrt{1 + \frac{2\alpha \pi^2 g_*}{45 M_{\mathrm{P}}^2} T^4}.
\label{eq:kappa_T}
\end{equation}

To gain further physical insight, we evaluate the asymptotic behavior of Eq.~\eqref{eq:Rdot_T_exact} in the two fundamental energy limits:

\begin{itemize}
    \item \textbf{Weak Gauss-Bonnet correction (weak coupling) regime ($\alpha H^2 \ll 1$):} \\

    Expanding $\kappa$ up to the first leading order in the Gauss--Bonnet coupling parameter $\alpha$,  $\kappa(T) \simeq 1 + \frac{\alpha \pi^2 g_*}{45 M_{\mathrm{P}}^2} T^4$, the time derivative of the Ricci scalar becomes:
    \begin{equation}
    \dot{R}(T) \simeq -\frac{32\sqrt{3}\alpha}{9 M_{\mathrm{P}}^5} \left( \frac{\pi^2 g_*}{30} \right)^{5/2} T^{10} + \mathcal{O}(\alpha^2).
    \label{eq:Rdot_T_low_energy}
    \end{equation}
  Equation~\eqref{eq:Rdot_T_low_energy} clearly demonstrates that, in the ideal radiation-dominated era, $\dot{R}$ vanishes identically in the standard GR limit ($\alpha\to0$). In contrast, the leading Gauss--Bonnet correction generates a non-vanishing contribution proportional to $\alpha T^{10}$, thereby enabling gravitational baryogenesis even for an ideal radiation fluid with $\omega=1/3$.

  Substituting the weak coupling derivative $\dot{R}(T_D)$ from Eq.~\eqref{eq:Rdot_T_low_energy} into Eq.~\eqref{8}, we obtain:
\begin{align}
\left( \frac{n_b}{s} \right) &\simeq \frac{15 g_b}{4\pi^2 g_{*}} \frac{1}{M_\star^2 T_D} \left[ \frac{32\sqrt{3}\alpha}{9 M_{\mathrm{P}}^5} \left( \frac{\pi^2 g_*}{30} \right)^{5/2} T_D^{10} \right] \nonumber \\[8pt]
&= \frac{2\pi^3 g_b g_*^{3/2}}{135\sqrt{10}} \frac{\alpha T_D^9}{M_\star^2 M_{\mathrm{P}}^5} + \mathcal{O}(\alpha^2).
\label{eq:nB_s_low_energy}
\end{align}
\end{itemize}
    Eq.~\eqref{eq:nB_s_low_energy} demonstrates that the baryon-to-entropy ratio in the weak Gauss–Bonnet correction regime is directly proportional to the Gauss--Bonnet coupling parameter $\alpha$ and exhibits a steep power-law temperature dependence of $T_D^9$.

To determine the decoupling temperature $T_D$, we utilize the freeze-out condition for baryon number-violating processes \eqref{eq:freeze_out}. By substituting the interaction rate  and using the expanded Hubble rate including the first-order Gauss--Bonnet correction,
\begin{equation}
    H(T) \simeq \sqrt{\frac{\pi^2 g_*}{90}}\frac{T^2}{M_{\mathrm{P}}} \left[ 1 - \frac{\alpha \pi^2 g_*}{180 M_{\mathrm{P}}^2} T^4 \right],
    \label{eq:H_weak_expanded}
\end{equation}
 Decoupling temperature is derived as
\begin{equation}
    T_D \simeq T_{D,0} \left[ 1 - \frac{\alpha \pi^2 g_*}{180(2n-1) M_{\mathrm{P}}^2} T_{D,0}^4 \right],
    \label{eq:TD_weak_coupling_final}
\end{equation}
where $T_{D,0} \equiv \left( \sqrt{\frac{\pi^2 g_*}{90}} \frac{M_B^{2n}}{M_{\mathrm{P}}} \right)^{\frac{1}{2n-1}}$ is the standard decoupling temperature in General Relativity.

      \begin{itemize}

   \item \textbf{ Gauss-Bonnet-dominated (strong coupling) regime ($\alpha H^2 \gg 1$):} \\

    In the strong coupling regime where the Gauss--Bonnet term dominates over the Einstein--Hilbert term ($\kappa(T) \gg 1$), we have $\kappa(T) \simeq \sqrt{\frac{2\alpha \pi^2 g_*}{45}}\frac{T^2}{M_{\mathrm{P}}}$ . In this limit, Eq.~\eqref{eq:Rdot_T_exact} simplifies to:
    \begin{equation}
    \dot{R}(T) \simeq -\frac{4 \cdot 3^{1/4}}{\alpha^{3/4} M_{\mathrm{P}}^{3/2}} \left( \frac{\pi^2 g_*}{30} \right)^{3/4} T^3.
    \label{eq:Rdot_T_high_energy}
    \end{equation}
 In the asymptotic strong coupling regime, substituting Eq.~\eqref{eq:Rdot_T_high_energy} into Eq.~\eqref{8} yields:

\begin{align}
\left( \frac{n_b}{s} \right) &\simeq \frac{15 g_b}{4\pi^2 g_*} \frac{1}{M_\star^2 T_D} \left[ \frac{4 \cdot 3^{1/4}}{\alpha^{3/4} M_{\mathrm{P}}^{3/2}} \left( \frac{\pi^2 g_*}{30} \right)^{3/4} T_D^3 \right] \nonumber \\[8pt]
&\simeq \frac{5\sqrt{3}\, g_b}{10^{3/4} \sqrt{\pi}\, g_*^{1/4}} \frac{T_D^2}{\alpha^{3/4} M_\star^2 M_{\mathrm{P}}^{3/2}}.
\label{eq:nB_s_high_energy}
\end{align}

    Interestingly, in the  Gauss--Bonnet-dominated  limit, the generated baryon asymmetry scales inversely with the Gauss--Bonnet parameter as $\alpha^{-3/4}$ and has a milder temperature dependence of $T_D^2$.

Similarly, in this regime , the Hubble parameter is given by
\begin{equation}
    H(T) \simeq \left( \frac{\pi^2 g_*}{90 \alpha M_{\mathrm{P}}^2} \right)^{1/4} T.
    \label{eq:H_strong}
\end{equation}
Applying the freeze-out condition ,the decoupling temperature is obtained as
\begin{equation}
    T_D \simeq \left( \frac{\pi^2 g_*}{90 \alpha M_{\mathrm{P}}^2} \right)^{\frac{1}{8n}} M_B.
    \label{eq:TD_strong}
\end{equation}

\end{itemize}

\subsection{Baryogenesis in the Intermediate Reheating era}
The intermediate transitional phase that connects the scalar-field-dominated
epoch to the onset of a fully thermalized radiation-dominated era may involve
rich and complex physical phenomena going beyond standard perturbative decay
processes~\cite{anari}. As discussed in
Refs.~\cite{kofman1997,podolsky2006}, when an oscillating scalar field is
coupled to other bosonic degrees of freedom, its rapid coherent oscillations
can induce non-perturbative particle production through broad parametric
resonance. The evolution of the coupled bosonic modes is then governed by
Mathieu- or Hill-type equations with time-dependent frequencies, which can lead
to non-thermal particle production, exponential amplification of the modes, and
collective quantum phenomena such as Bose condensation
\cite{anari,boyanovsky1996}. Under such strongly non-equilibrium conditions the
standard perturbative decay description~\cite{Kolb1990} may cease to be
adequate, and a homogeneous, coherently oscillating scalar field alone may no
longer provide a complete description of the cosmic dynamics~\cite{allahverdi2010}.

These non-linear and collective effects significantly modify the effective equation of state throughout the reheating history. To provide a phenomenological yet concrete bridge between the two asymptotic regimes, one can employ a continuous, time-dependent parameterizations of the effective equation of state \cite{saha2020}:
\begin{equation}
w_{\mathrm{eff}}(N) = w_f + (w_i - w_f)\,e^{-N/N_t},
\label{eq:weff_disc}
\end{equation}
where $N = \ln(a/a_{\mathrm{i}})$ denotes the number of $e$-folds elapsed since the onset of reheating, and $N_t$ characterizes the duration scale of the transition. This parametrization provides a convenient description of the intermediate cosmological evolution without requiring a detailed treatment of the underlying non-perturbative particle-production processes. For a quadratic minimum of the scalar field potential ($p=2$), setting $w_i = 0$ and $w_f = 1/3$ yields the smooth interpolation $w_{\mathrm{eff}}(N) = \frac{1}{3}\left(1 - e^{-N/N_t}\right)$. Consequently, the cosmic energy density evolves analytically as
\begin{equation}
\rho(N) = \rho_{i}\,\exp\left[ -4N + N_t\left(1 - e^{-N/N_t}\right) \right],
\label{eq:rho_N_disc}
\end{equation}
where $\rho_{i}$ characterized by  the beginning of the intermediate reheating era.
Substituting Eqs.~\eqref{eq:weff_disc} and \eqref{eq:rho_N_disc} into our general expression for $\dot{R}$ enables a semi-analytical evaluation of the dynamical curvature derivative $\dot{R}(N)$
\begin{equation}
\dot{R}(N) = -\frac{3H(N)\rho(N)}{M_P^2 \kappa(N)} \left\{ \frac{4 - e^{-N/N_t}}{3\kappa^2(N)} \left[ e^{-N/N_t} + \frac{\kappa^2(N) - 1}{2} \left(4 + e^{-N/N_t}\right) \right] + \frac{1}{3N_t} e^{-N/N_t} \right\}.
\end{equation}

To obtain  baryon asymmetry $\frac{n_b}{s}$ strictly in terms of the number of $e$-folds $N$, we introduce the dimensionless energy density profile function:
\begin{equation}
\mathcal{E}(N) \equiv \exp\left[ -4N + N_t\left(1 - e^{-N/N_t}\right) \right],
\label{eq:dimless_profile}
\end{equation}
such that the background energy density evolves as $\rho(N) = \rho_{i}\mathcal{E}(N)$. Consequently, the modified gravity auxiliary function $\kappa(N)$ and the physical branch of the Hubble expansion rate $H(N)$ are cast directly in terms of $N$ as:
\begin{equation}
\kappa(N) = \sqrt{1 + \frac{4\alpha \rho_{i}}{3M_P^2}\mathcal{E}(N)},
\label{eq:kappa_explicit_N}
\end{equation}
\begin{equation}
H(N) = \left\{ \frac{1}{2\alpha}\left( \sqrt{1 + \frac{4\alpha \rho_{i}}{3M_P^2}\mathcal{E}(N)} - 1 \right) \right\}^{1/2}.
\label{001}
\end{equation}

Substituting Eqs.~(\ref{eq:dimless_profile}--\ref{001}) into the gravitational baryogenesis formula \eqref{8},  we arrive at the  analytical expression:
\begin{equation}
\small
\begin{aligned}
\left.\frac{n_b}{s}\right|_{T_D}= {}&\frac{45g_b}{4\pi^2 g_* M_\star^2}\frac{\rho_{i}\mathcal{E}(N_D)}
{M_P^2 T_D\sqrt{1+\dfrac{4\alpha\rho_{i}}{3M_P^2}\mathcal{E}(N_D)}}\left\{\frac{1}{2\alpha}\left[
\sqrt{1+\frac{4\alpha\rho_{i}}{3M_P^2}\mathcal{E}(N_D)}-1\right]\right\}^{1/2}\\&\times\left\{\frac{4-e^{-N_D/N_t}}
{3\left(1+\dfrac{4\alpha\rho_{i}}{3M_P^2}\mathcal{E}(N_D)\right)}\left[e^{-N_D/N_t}+\frac{2\alpha\rho_{i}}{3M_P^2}
\mathcal{E}(N_D)\left(4+e^{-N_D/N_t}\right)\right]+\frac{e^{-N_D/N_t}}{3N_t}\right\}.
\end{aligned}
\label{01}
\end{equation}

Since the end of inflation marks the onset of the reheating epoch ($N=0$), and the number of e-folds from onset of the reheating epoch to decoupling time characterized by $N_D$. The initial background energy density satisfies $\rho_{i} \equiv \rho_\phi(T_i)$. Also, decoupling temperature $T_D$ in Eq.~\eqref{01} can be obtained from $\Gamma_B=H(N_D)$ in the following manner
\begin{equation}
T_D=\Big(M_B^{2n}H(N_D)\Big)^{1/(2n+1)}.
\end{equation}

 Depending on the strength of the Gauss--Bonnet coupling, this matching condition manifests in two  regimes:
Eq.~\eqref{01} transparently delineates how the combined effects of the non-vanishing derivative of the equation of state ($\propto N_t^{-1} e^{-N/N_t}$) and the higher-curvature Gauss--Bonnet corrections ($\alpha \neq 0$) dynamically sustain a non-zero baryon asymmetry throughout the continuous reheating transition, circumventing the standard vanishing problem associated with an abrupt transition to a radiation-dominated regime ($w = 1/3$).
In conventional gravitational baryogenesis scenarios, the post-inflationary reheating phase is typically approximated as an instantaneous transition or treated with an oversimplified constant equation of state parameter ($w_{\mathrm{eff}} \approx 0$). However, non-perturbative lattice simulations carried out by \cite{saha2020} explicitly demonstrate that the growth of daughter-field inhomogeneities and backreaction effects drive a remarkably rapid transition of the cosmic background towards a radiation-dominated regime ($w \to 1/3$) within merely a few $e$-folds  \cite{saha2020}.

\section{Numerical Analysis}

In the preceding sections, we investigated four distinct physical regimes determined by constraints on the model parameters, namely the density ratio $r\equiv {\rho }_{r}/{\rho }_{\varphi }$, the strength of the Gauss-Bonnet coupling parameter $Z\equiv \alpha H^{2}$, and the decay rate ratio ${\Gamma }_{\varphi }/H$.
Throughout our analysis, we assume that the ratio $\Gamma_{\varphi}/H$ remains much smaller than unity during the reheating era. The four regimes are categorized based on the interplay between $r$ and $Z$ as follows:
\begin{enumerate}
\item[(i)] A scalar-field-dominated era at weak coupling regime $(r\ll1, Z\ll1)$, \item[(ii)] A scalar-field-dominated era at strong coupling regime $(r\ll1, Z\gg1)$,
\item[(iii)] A radiation-dominated era at weak coupling regime $(r\gg1, Z\ll1)$, and
\item[(iv)] A radiation-dominated era at strong coupling regime $(r\gg1, Z\gg1)$.
\end{enumerate}

In this section, we conduct a numerical analysis of gravitational baryogenesis across the four regimes identified earlier, as well as within the intermediate reheating scenario. By choosing suitable model parameters, we calculate the generated baryon asymmetry and compare our results with the observational constraints.

In scalar-field-dominated era at weak coupling regime we can write the $r$ and $Z$ at decoupling temperature $T_D$, in the following manner
\begin{equation}
Z\approx{\alpha \pi^2 g_{\star} T_{D}^8\over 90 T_{RD}^4 M_P^2},\qquad r\approx\Big({T_{RD}\over T_D}\Big)^4.
\end{equation}
In this regime $(r\ll1,Z\ll1)$, the temperature dependence of the Hubble parameter $H$ indicates that $H$ is an increasing function of temperature, equaling the decay rate $H(T)\approx{\Gamma}_{\varphi}$ at the reheating temperature $T_{RD}$. Subsequently, $H$ grows rapidly until it becomes comparable to the baryon-number interaction rate $H(T)\approx{\Gamma}_{B}$ at the decoupling temperature $T_D$.

\begin{figure}[H]
\begin{center}
  \scalebox{0.35}{\includegraphics{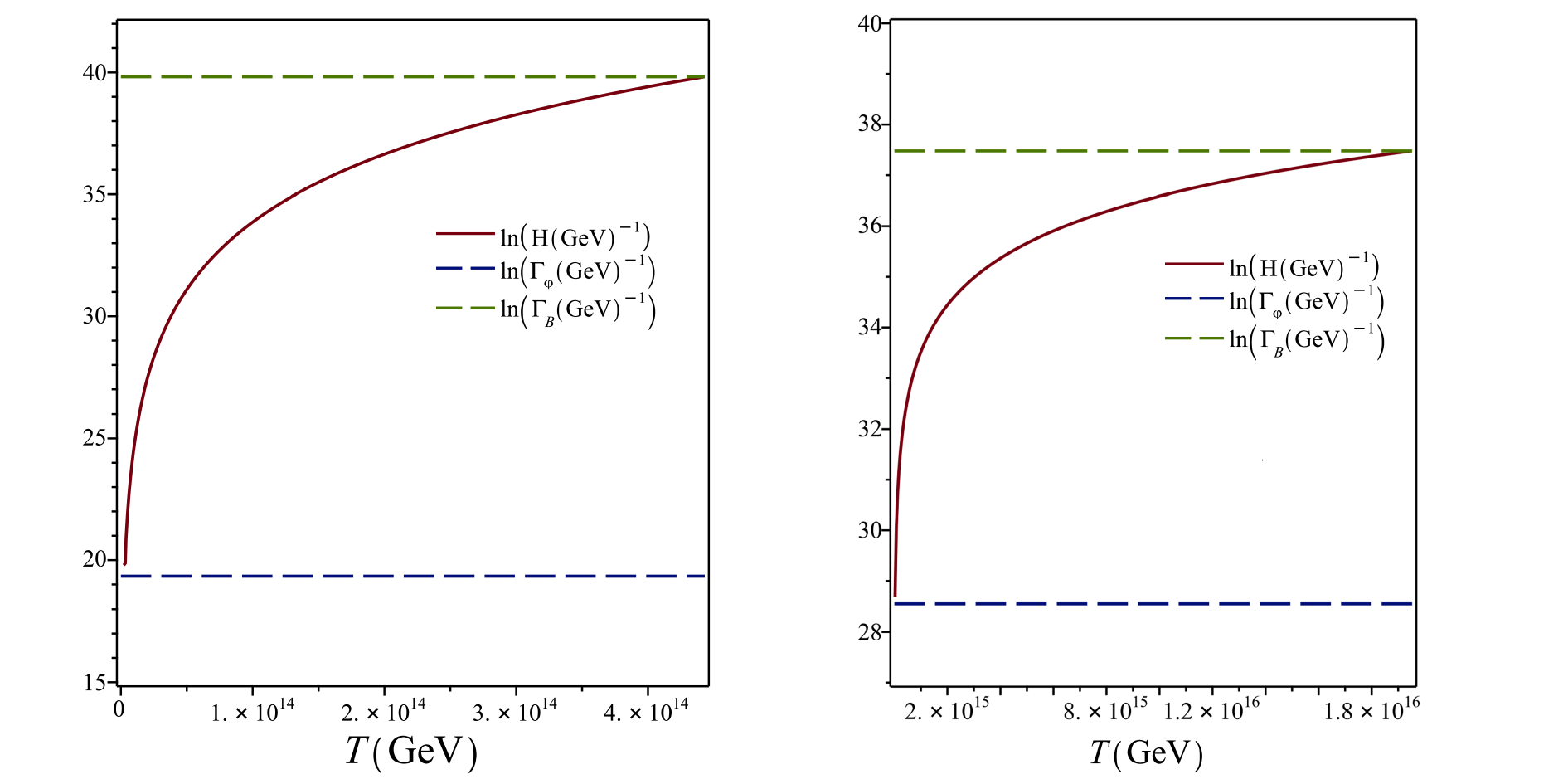}}
   \end{center}
  \caption{\footnotesize (Color online) The temperature dependence of the natural logarithm of the Hubble parameter, $\ln(H/GeV)$ (solid red curve), the decay rate, $\ln(\Gamma_\varphi/GeV)$ (dashed blue line), and the baryon–number interaction rate, $\ln(\Gamma_B/GeV)$ (dash green line), in the scalar-field-dominated era at weak coupling regime $(r\ll1, Z\ll1)$ (left panel) (using Eqs. \eqref{eq:H_s_weak_diluted} and \eqref{eq:TD_s_weak_diluted}) and in the scalar-field-dominated era at strong coupling regime $(r\ll1, Z\gg1)$ (right panel) (using Eq.s \eqref{eq:H-s_strong_obs}) and \eqref{eq:TD_strong_reheating_final}). The curves in left panel are plotted for $n=2$, $M_\star=10^{-3}M_p$, $M_B=4\times 10^{-5}M_p$ $T_{RD}=2\times 10^{-7}M_p$, $\alpha=10^{-3}M_p^{-2}$. The curves in right panel are plotted for $n=2$, $M_\star=10^{-2}M_p$, $M_B=8\times 10^{-3}M_p$, $T_{RD}=10^{-6}M_p$, $\alpha=5\times10^{5}M_p^{-2}$.}
  \label{fig1}
\end{figure}

The two crossings in the left and right panels of Fig.\ref{fig1} carry the physical information about the thermal history of the scalar-field-dominated era.
The intersection of the Hubble parameter with the decay rate, $H\left(T\right)\simeq {\Gamma }_{\varphi}$, defines the reheating temperature $T_{RD}$, at which the scalar field decays efficiently and its energy is transferred to the radiation bath. The intersection of $H\left(T\right)$ with the baryon–number interaction rate, $H\left(T\right)\simeq {\Gamma }_{B}$, defines the decoupling (freeze-out) temperature $T_{D}$, below which B-violating interactions fall out of equilibrium and the baryon asymmetry can no longer be erased. The Figures \ref{fig1}, left and right panel, show that $T_D>T_{RD}$, so the B-violating processes decouple while the Universe is still scalar-field dominated, i.e., before the radiation bath is fully established. This ordering is a necessary consistency condition for gravitational baryogenesis: the asymmetry is generated at $T_{D}$ and then survives the subsequent reheating stage. In addition, throughout the interval of interest, $[T_{RD},T_{D}]$, one has ${\Gamma }_{\varphi}\ll H$, which is precisely the defining condition of the weak coupling and strong coupling scalar-field-dominated regimes considered here.

\begin{figure}[H]
\begin{center}
  \scalebox{0.35}{\includegraphics{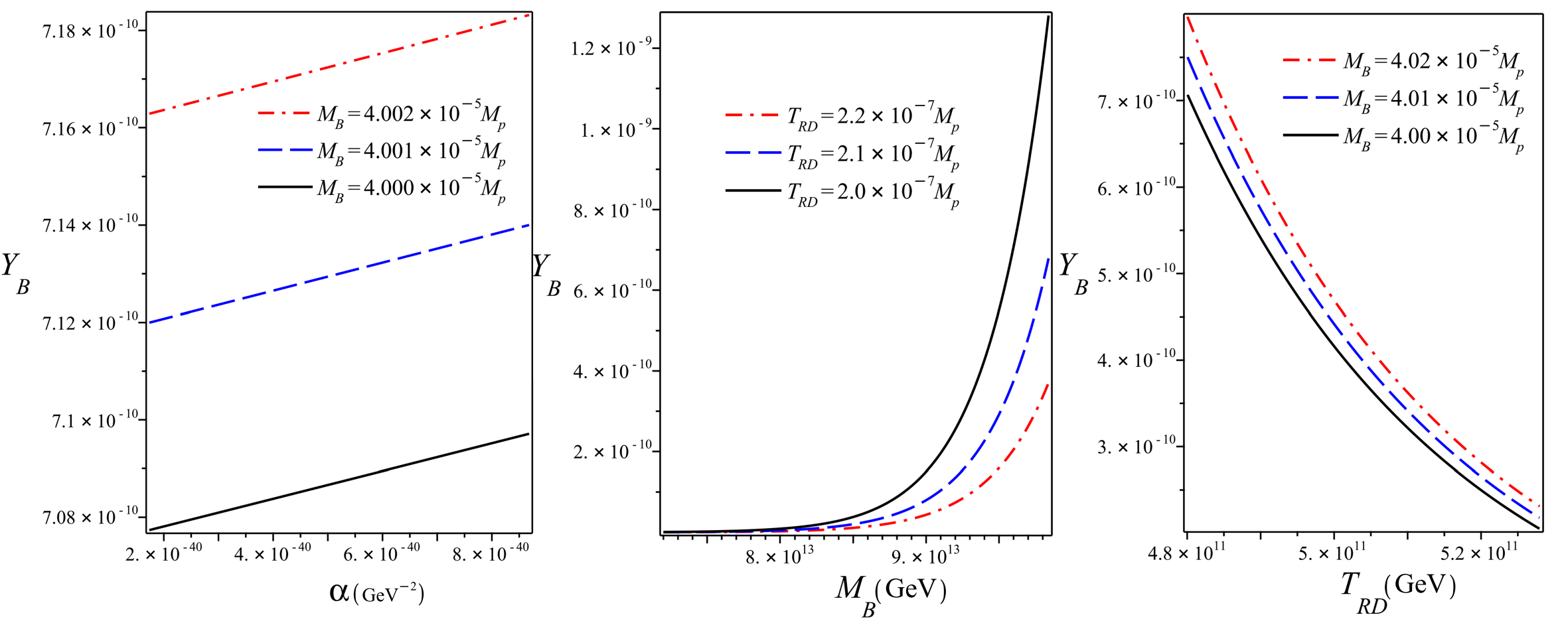}}
     \end{center}
\caption{ \footnotesize (Color online) The baryon-to-entropy ratio $Y_{B}$ as a function of model parameters $\alpha$, $M_B$ and $T_{RD}$, in the scalar-field-dominated era at weak coupling regime $(r\ll1, Z\ll1)$ (using Eq.\eqref{eq:nb_s_weak_diluted}). Left panel: $Y_{B}$ versus $\alpha$, for different values of $M_{B}$, at a fixed reheating temperature $T_{RD}=2\times 10^{-7}M_p$. Center panel: $Y_{B}$ versus $M_B$, for various values of $T_{RD}$ with $\alpha=10^{-3}M_p^{-2}$. Right panel: $Y_{B}$ versus $T_{RD}$, for different values of $M_{B}$ with $\alpha=10^{-3}M_p^{-2}$. Unless otherwise indicated, the baseline parameters are set to $n=2$, and $M_\star=10^{-3}M_p$.}
  \label{fig2}
\end{figure}

Fig. \ref{fig2} shows the dependence of the baryon-to-entropy ratio, $Y_{B}$, on $\alpha$, $M_{B}$, and $T_{RD}$. In the left panel, $Y_{B}$ increases approximately linearly with $\alpha$ over the range shown.
The curves are ordered by $M_{B}$: larger values of $M_{B}$ yield slightly larger values of $Y_{B}$ throughout the plotted interval.
The middle panel shows a rapid increase in $Y_{B}$ with $M_{B}$. The growth is modest at lower $M_{B}$, then becomes markedly steeper toward the upper end of the range. For a given $M_{B}$, the curves also depend strongly on $T_{RD}$: the lower-$T_{RD}$ curve gives the largest $Y_{B}$, while the higher-$T_{RD}$ curve gives the smallest.
In the right panel, $Y_{B}$ decreases monotonically as $T_{RD}$ increases. The curves remain ordered by $M_{B}$, with the largest $M_{B}$ producing the largest $Y_{B}$ over the plotted range.
Overall, the three panels indicate that $Y_{B}$ is positively correlated with $\alpha$ and $M_{B}$, and negatively correlated with $T_{RD}$ in the parameter ranges considered.
In this figure, the curves are plotted around the benchmark model parameters $n=2$, $M_\star=10^{-3}M_p$, $M_B=4\times 10^{-5}M_p$ $T_{RD}=2\times 10^{-7}M_p$, $\alpha=10^{-3}M_p^{-2}$. For these values, the decoupling temperature is found to be $5.25\times 10^{14}GeV$ and the values of dimensionless parameters $Z$ and $r$ at the decoupling time are $Z=3.8\times 10^{-5}$ and $r=6.9\times 10^{-13}$.
The parameter $Z$ remains extremely small near the reheating temperature $T_{RD}$, but exhibits a sharp, non-linear upward surge as the temperature decreases toward the decoupling temperature $T_{D}$. This monotonic behavior ensures the consistency of the condition $Z\ll1$ throughout the regime spanning from the reheating temperature to the decoupling temperature.
Conversely, the parameter $r$ starts at a high value $(\backsim 0.8)$ at lower temperatures $T$ or near $T_D$ and drops precipitously toward zero as the temperature increases. This behavior ensures the consistency of the condition $r\ll1$ throughout the regime spanning from the reheating temperature to the decoupling temperature.

In scalar-field-dominated era at strong coupling regime we can write the $r$ and $Z$ at the decoupling temperature $T_D$, in the following manner
\begin{equation}
Z\approx\sqrt{\alpha \pi^2 g_{\star}\over90} {T_{D}^{8/3}\over M_p T_{RD}^{2/3}},\qquad r\approx\Big({T_{RD}\over T_D}\Big)^{4/3}.
\end{equation}

\begin{figure}[H]
\begin{center}
 \scalebox{0.35}{\includegraphics{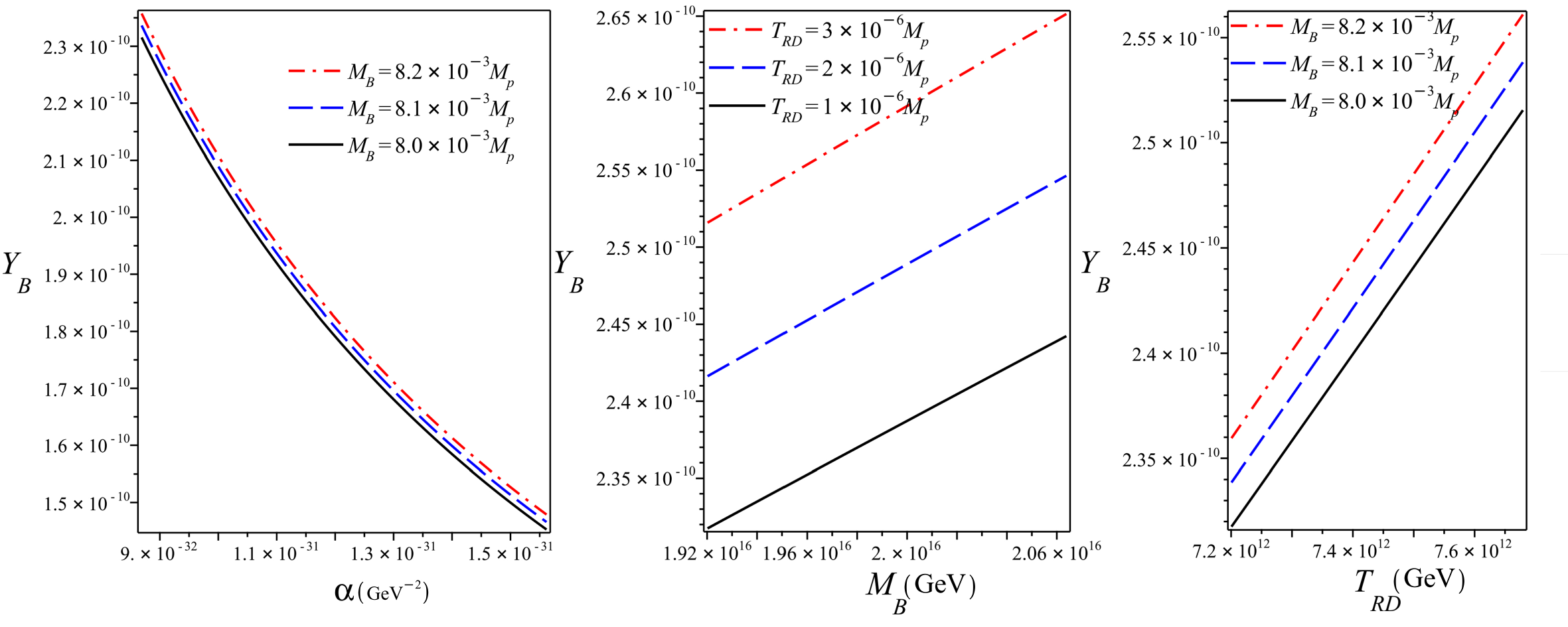}}
     \end{center}
\caption{\footnotesize (Color online) The baryon-to-entropy ratio $Y_{B}$ as a function of model parameters $\alpha$, $M_B$ and $T_{RD}$, in the scalar-field-dominated era at strong coupling regime $(r\ll1, Z\gg1)$ (using Eq. \eqref{eq:baryon_asymmetry_strong_obs}). Left panel: $Y_{B}$ versus $\alpha$, for different values of $M_{B}$, at a fixed reheating temperature $T_{RD}=10^{-6}M_p$. Center panel: $Y_{B}$ versus $M_B$, for various values of $T_{RD}$ with $\alpha=5\times10^{5}M_p^{-2}$. Right panel: $Y_{B}$ versus $T_{RD}$, for different values of $M_{B}$ with $\alpha=5\times 10^{5}M_p^{-2}$. Unless otherwise indicated, the baseline parameters are set to $n=2$, and $M_\star=10^{-2}M_p$.}
  \label{fig3}
\end{figure}

The behavior of the Hubble parameter $H$ and the dimensionless parameters $Z$, and $r$ in this region $(r\ll1,Z\gg1)$ is broadly similar to that in the preceding region.
Fig. \ref{fig3} displays the behavior of the baryon-to-entropy ratio, $Y_{B}$, on $\alpha$, $M_{B}$, and $T_{RD}$.
In the left panel, $Y_{B}$ decreases with $\alpha$ over the range shown. The curves are ordered by $M_{B}$: larger values of $M_{B}$ yield slightly larger values of $Y_{B}$ throughout the plotted interval.
The middle panel shows a linearly increase in $Y_{B}$ with $M_{B}$ for a given $T_{RD}$. The curves also depend strongly on $T_{RD}$: the higher-$T_{RD}$ curve gives the largest $Y_{B}$.
In the right panel, $Y_{B}$ increases monotonically as reheating temperature $T_{RD}$ increases. The curves remain ordered by $M_{B}$, with the largest $M_{B}$ producing the largest $Y_{B}$ over the plotted range. In Fig. \ref{fig3}, the curves are plotted around the benchmark model parameters $n=2$, $M_\star=10^{-2}M_p$, $M_B=8\times 10^{-3}M_p$, $T_{RD}=10^{-6}M_p$, $\alpha=5\times10^{5}M_p^{-2}$. For these values, the decoupling temperature is found to be $1.95\times 10^{16}GeV$ and the values of dimensionless parameters $Z$ and $r$ at the decoupling time are $Z=31$ and $r=2.6\times 10^{-5}$.

\begin{figure}[H]
\begin{center}
\scalebox{0.35}{\includegraphics{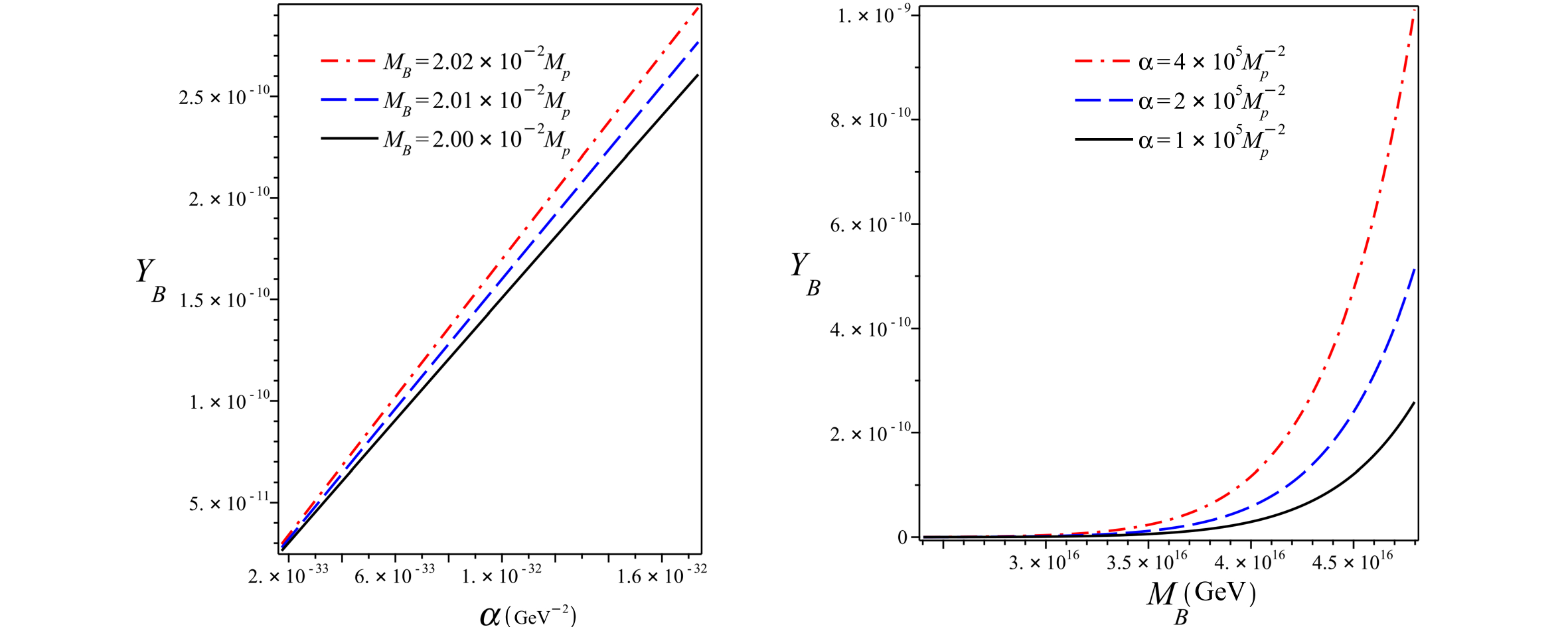}}
 \end{center}
\caption{\footnotesize (Color online) The baryon-to-entropy ratio $Y_{B}$ as a function of model parameters $\alpha$ and $M_B$ in the radiation-dominated era at weak coupling regime $(r\gg1, Z\ll1)$ (using Eq. \eqref{eq:nB_s_low_energy}). Left panel: $Y_{B}$ versus $\alpha$, for different values of $M_{B}$. Right panel: $Y_{B}$ versus $M_B$, for various values of $\alpha$. Unless otherwise indicated, the baseline parameters are set to $n=2$, and $M_\star=10^{-1}M_p$.}
\label{fig4}
\end{figure}

In radiation-dominated era at weak coupling regime $(r\gg1,Z\ll1)$ we can write $Z$ at decoupling temperature $T_D$, in the following manner
\begin{equation}
Z\approx{\alpha \pi^2 g_{\star} T_{D}^4\over 90 M_P^2}.
\end{equation}
Fig. \ref{fig4} displays the behavior of the baryon-to-entropy ratio $Y_{B}$ as a function of the Gauss-Bonnet parameter $\alpha$ and the mass scale $M_{B}$.
As demonstrated by the curves, $Y_{B}$ increases with increase of $\alpha$. Furthermore, an increase in $M_{B}$ systematically shifts the generated baryon asymmetry upward. These results show that the final value of $Y_{B}$ is highly sensitive to variations in $M_{B}$ and can successfully accommodate the observed cosmological baryon asymmetry $(Y_{B}\sim {10}^{-10})$ for appropriate choices of $M_{B}$.
In this figure, the curves are plotted around the benchmark model parameters $n=2$, $M_\star=10^{-1}M_p$, $M_B=2\times 10^{-2}M_p$, $\alpha=4\times10^{5}M_p^{-2}$. For these values, the decoupling temperature is found to be $1.98\times 10^{16}GeV$ and the values of dimensionless parameter $Z$ at the decoupling time is $Z=0.021$.

Finally, In radiation-dominated era at strong coupling regime $(r\gg1,Z\gg1)$, we can write the $Z$ at decoupling temperature $T_D$, in the following manner
\begin{equation}
Z\approx\sqrt{\alpha \pi^2 g_{\star}\over90} {T_{D}^{2}\over M_p}.
\end{equation}

\begin{figure}[H]
\begin{center}
  \scalebox{0.35}{\includegraphics{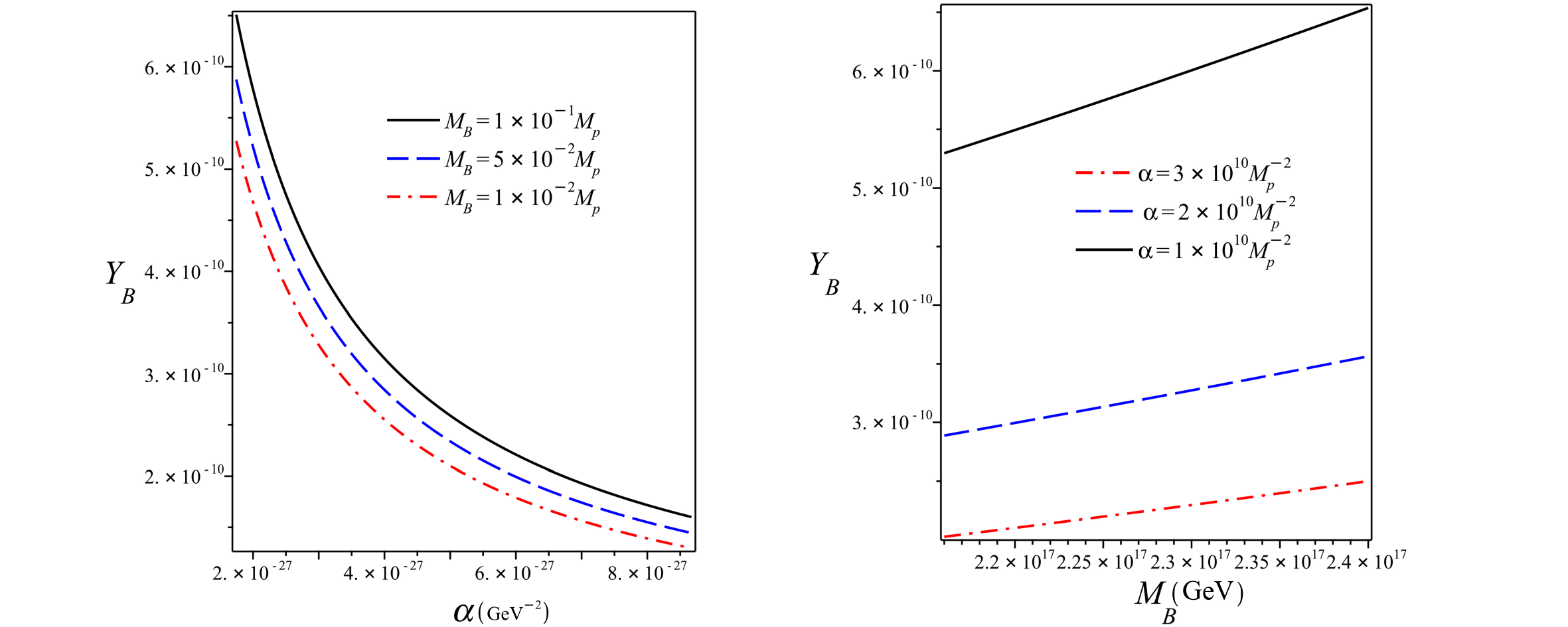}}
     \end{center}
\caption{\footnotesize (Color online) The baryon-to-entropy ratio $Y_{B}$ as a function of model parameters $\alpha$, $M_B$, in the radiation-dominated era at strong coupling regime $(r\gg1, Z\gg1)$ (using Eq. \eqref{eq:nB_s_high_energy}). Left panel: $Y_{B}$ versus $\alpha$, for different values of $M_{B}$. Right panel $Y_{B}$ versus $M_B$, for various values of $\alpha$. Unless otherwise indicated, the baseline parameters are set to $n=2$, and $M_\star=10^{-1}M_p$.}
  \label{fig5}
\end{figure}

Fig. \ref{fig5} displays the behavior of the baryon-to-entropy ratio $Y_{B}$ as a function of the Gauss-Bonnet parameter $\alpha$ and the mass scale $M_{B}$ in this regime.
As demonstrated by the curves, $Y_{B}$ decreases with increase $\alpha$. Furthermore, an increase in $M_{B}$ systematically shifts the generated baryon asymmetry upward.
In Fig. \ref{fig5}, the curves are plotted around the benchmark model parameters $n=2$, $M_\star=10^{-1}M_p$, $M_B=5\times 10^{-2}M_p$, $\alpha=10^{10}M_p^{-2}$. For these values, the decoupling temperature is found to be $3.10\times 10^{16}GeV$ and the values of dimensionless parameter $Z$ at the decoupling time is $Z=33$.

In Table 5.1, we present representative sets of model parameters for gravitational baryogenesis in the four regimes characterized by the combinations $(r\ll1,Z\ll1)$, $(r\ll1,Z\gg1)$, $(r\gg1,Z\ll1)$, and $(r\gg1,Z\gg1)$
\begin{center}\label{5.1}
\begin{tabular}[t]{ccccccccc}
\hline
\multicolumn{6}{c}{Table 5.1: Evaluation of the model's parameters} \\
\hline
~~~~ &~~~$r\ll1,Z\ll1$~~~ & ~~~$r\ll1,Z\gg1$~~~ & ~~~$r\gg1,Z\ll1$~~~ & ~~~$r\gg1,Z\gg1$~~~ & \\
\hline
$n$ & $2$ & $2$ & $2$ & $2$&  \\
\hline
$\alpha M_p^2$ & $10^{-3}$ & $5\times10^{5}$ & $10^{5}$ & $10^{10}$& \\
\hline
$M_B/M_p$ & $4\times 10^{-5}$ & $8\times10^{-3}$ & $2\times10^{-2}$ & $5.0\times10^{-2}$& \\
\hline
$M_\star/M_p$ & $10^{-3}$ & $10^{-2}$ & $10^{-1}$ & $10^{-1}$& \\
\hline
$T_{RD}/M_p$ & $2\times 10^{-7}$ & $3\times10^{-6}$ & $-$ & $-$& \\
\hline
$T_{D}/M_p$ & $2.19\times10^{-4}$ & $7.9\times10^{-3}$ & $8.17\times10^{-3}$ & $1.38\times10^{-2}$&  \\
\hline
$r$ & $6.95\times10^{-13}$ & $2.7\times10^{-5}$ & $-$ & $-$&  \\
\hline
$Z$ & $3.87\times10^{-5}$ & $29$ & $5.2\times10^{-3}$ & $33$&  \\
\hline
$Y_{B}$ & $7.07\times10^{-10}$ & $2.32\times10^{-10}$ & $2.60\times10^{-10}$ & $1.63\times10^{-10}$&  \\
\hline
\end{tabular}
\end{center}

In all four cases, we fix $n=2$ and choose the remaining model parameters to obtain baryon-to-entropy ratios compatible with the observational constraint. The table summarizes the corresponding values of $\alpha$, $M_B$, $M_\star$, the decoupling temperature $T_D$, and the dimensionless parameters $Z$ and $r$. For the weak-coupling regimes $Z\ll1$, the reheating temperature $T_{RD}$ and the parameter $r$ are also reported. The obtained baryon asymmetry $Y_B$ is $\sim10^{-10}$, for the four regimes. These results demonstrate that the gravitational baryogenesis mechanism can successfully reproduce the observed baryon asymmetry across all four regimes, corresponding to substantially different ranges of the model parameters.

To consider gravitational baryogenesis in the intermediate reheating era, we derive the dimensionless parameter $Z$ at the decoupling time $N_D$ in the following manner
\begin{equation}
Z=\alpha H^2(N_D) =  \frac{1}{2}\left( \sqrt{1 + \frac{4\alpha \rho_{i}}{3M_P^2}\mathcal{E}(N_D)} - 1 \right).
\end{equation}

\begin{figure}[H]
\begin{center}
  \scalebox{0.40}{\includegraphics{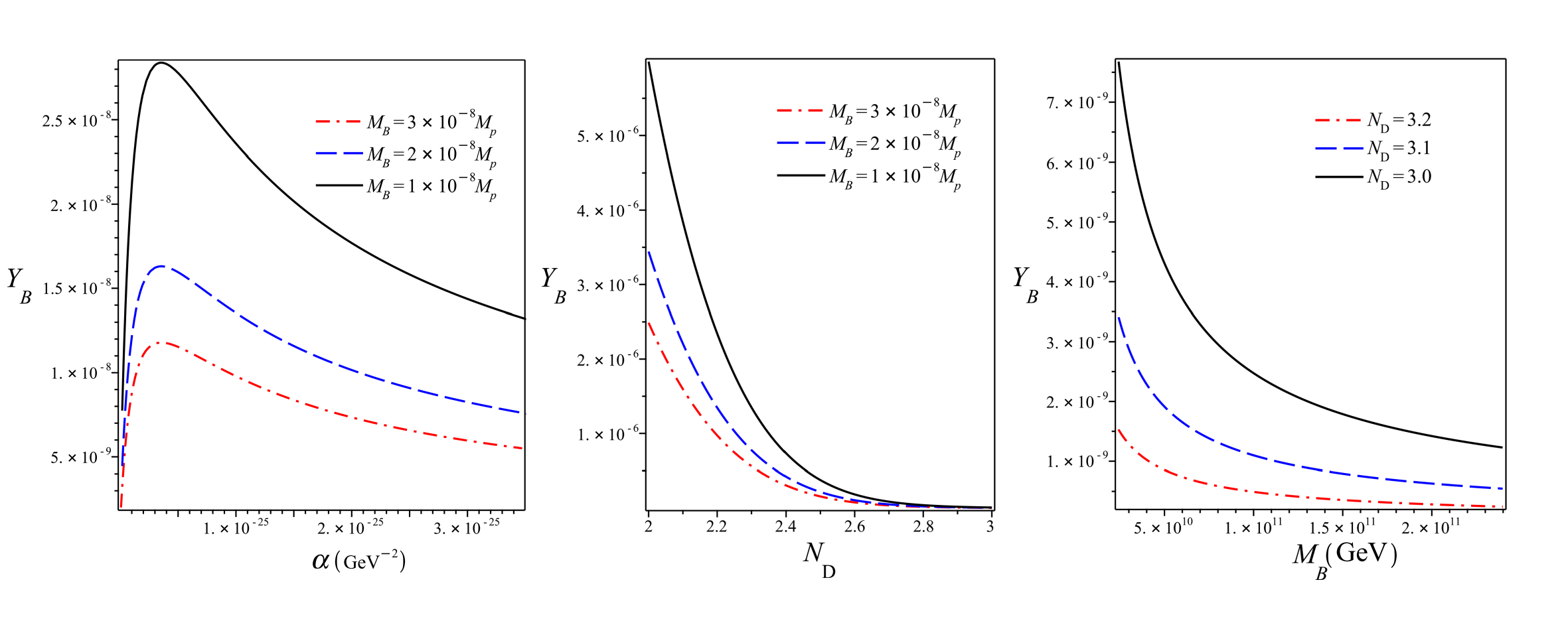}}
     \end{center}
\caption{\footnotesize (Color online) The baryon-to-entropy ratio $Y_{B}$ as a function of model parameters $\alpha$, $M_B$ and the number of e-folds $N_D$ in the intermediate reheating era (using Eq. \eqref{01}). Left panel: $Y_{B}$ versus $\alpha$, for different values of $M_{B}$. Center panel: $Y_{B}$ versus $N_D$, for various values of $M_B$. Right panel: $Y_{B}$ versus $M_B$, for different values of $N_{D}$. Unless otherwise indicated, the baseline parameters are set to $n=2$, and $M_\star=10^{-2}M_p$, $T_i=10^{-2}M_p$, $\alpha=10^{10}M_p^{-2}$, $N_D=3$ and $N_t=1$.}
  \label{fig6}
\end{figure}

In Fig. \ref{fig6} The baryon-to-entropy ratio $Y_{B}$ as a function of the Gauss-Bonnet parameter $\alpha$, the mass scale $M_{B}$, and the e-folding number $N_{D}$ during the intermediate reheating era has been depicted.
Left panel: In the left panel, we illustrate the behavior of $Y_{B}$ as a function of $\alpha$ for distinct values of $M_{B}$. The curves exhibit a non-monotonic profile characterized by a sharp initial ascent followed by a distinct maximum at $\alpha \approx 0.35\times {10}^{-25}$, beyond which $Y_{B}$ undergoes a gradual, monotonic decrease. A clear inverse hierarchy with respect to $M_{B}$ is manifested, wherein smaller values of $M_{B}$ significantly amplify the resulting baryon asymmetry.
This dependence of $Y_{B}$ on the Gauss-Bonnet coupling parameter $\alpha$ during the intermediate reheating era aligns consistently with its behavior established in the preceding sections across various asymptotic regimes of $Z$. Specifically, in the weak coupling regimes $Z\ll1$, $Y_{B}$ exhibits a strictly decreasing trend with respect to $\alpha$ (as evidenced in the left panels of Figures. \ref{fig2} and \ref{fig4}), whereas in the strong decoupling regime $Z\gg1$, it demonstrates an increasing profile (as observed in the left panels of Figures \ref{fig3} and \ref{fig5}).
Center panel: The evolution of $Y_{B}$ as a function of the intermediate reheating e-fold parameter $N_{D}$ ranging from $2$ to $3$. The ratio displays a sharp, exponential-like suppression as $N_{D}$ increases, asymptoting toward negligible values near $N_{D}=3$. Consistent with the left panel, decreasing $M_{B}$ elevates the overall amplitude of $Y_{B}$.
Right panel: $Y_{B}$ plotted against the mass scale $M_{B}$ for various fixed values of $N_{D}$ ($N_{D}=3.0$ in solid black, $3.1$ in dashed blue, and $3.2$ in dash-dotted red). The profiles demonstrate a monotonic decay with respect to $M_{B}$, while higher values of $N_{D}$ further suppress the magnitude of the baryon asymmetry.

\begin{figure}[H]
\begin{center}
  \scalebox{0.35}{\includegraphics{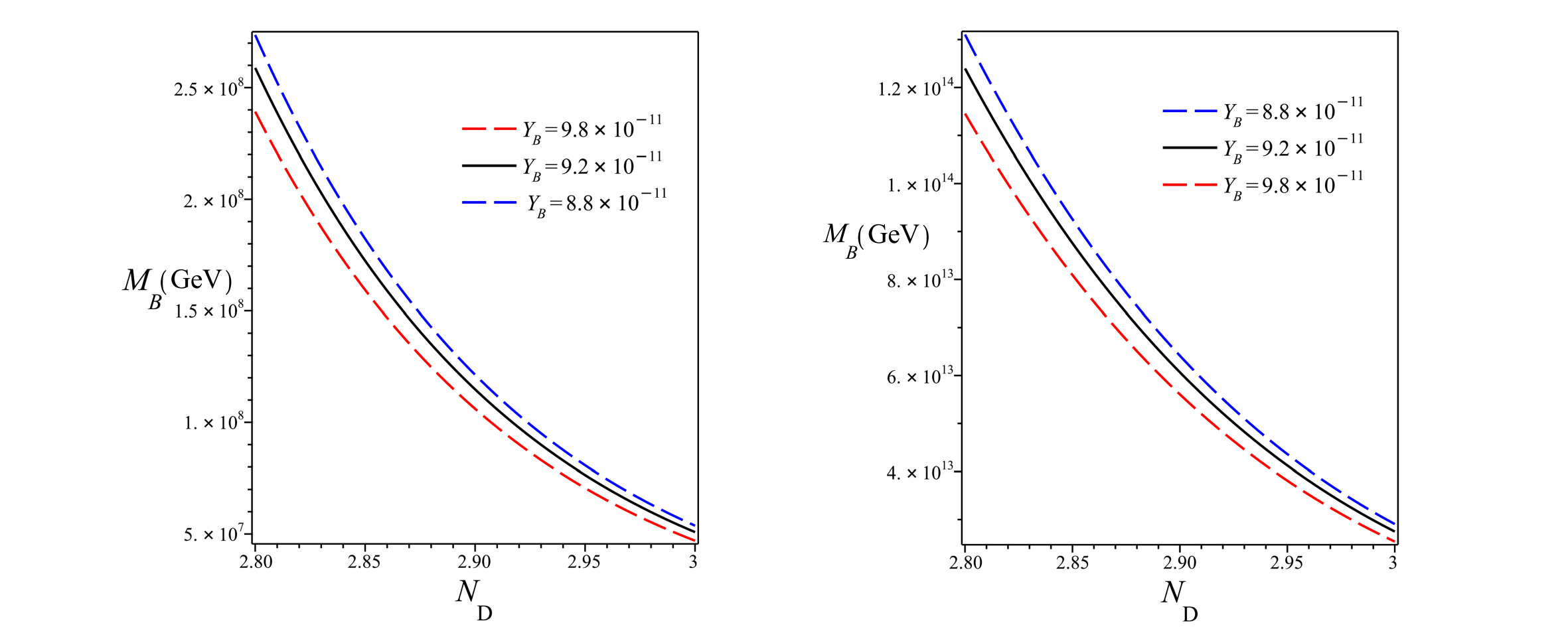}}
     \end{center}
     \caption{\footnotesize (Color online) Regions of $M_{B}$ and $N_{D}$ that yield the observed baryon-to-entropy ratio $Y_{B}=9.2\times {10}^{-11}$ (black solid line), accounting for the observational error margins (blue and red dashed lines) in the intermediate reheating era (using Eq. \eqref{01}). The left panel corresponds to the low decoupling temperature regime with $n=2$, $M_{\star }={10}^{-2}M_{p}$, $T_{i}={10}^{-2}M_{p}$, $\alpha ={10}^{11}M_{p}^{-2}$, and $N_{t}=1$. The right panel corresponds to the high decoupling temperature regime with $n=2$, $M_{\star }={10}^{-3}M_{p}$, $T_{i}={10}^{-3}M_{p}$, $\alpha ={10}^{10}M_{p}^{-2}$, and $N_{t}=1$.}
       \label{fig7}
\end{figure}

In Fig.\ref{fig7}, we investigate the allowed parameter space in the $M_{B} \text{-}N_{D}$ plane that successfully accounts for the observed baryon-to-entropy ratio, $Y_{B}=9.2\times {10}^{-11}$ (represented by the black solid line), together with its observational error margins ($Y_{B}=8.8\times {10}^{-11}$ and $9.8\times {10}^{-11}$, indicated by the blue and red dashed lines, respectively) during the intermediate reheating era.

The left panel displays the results for the low decoupling temperature regime, adopting the parameter set $n=2$, $M_{\star }={10}^{-2}M_{p}$, $T_{i}={10}^{-2}M_{p}$, $\alpha ={10}^{11}M_{p}^{-2}$, and $N_{t}=1$. In this regime, the mass scale $M_{B}$ spans the range of $5\times {10}^{7}GeV$ to $2.5\times {10}^{8}GeV$. The plot reveals a clear monotonic decreasing trend between $M_{B}$ and $N_{D}$, indicating that a larger number of e-folds at decoupling requires a smaller mass scale $M_{B}$ to reproduce the target baryon asymmetry.
Conversely, the right panel illustrates the high decoupling temperature regime, with parameter values set to $n=2$, $M_{\star }={10}^{-3}M_{p}$, $T_{i}={10}^{-3}M_{p}$, $\alpha ={10}^{10}M_{p}^{-2}$, and $N_{t}=1$. Due to the modification in the initial temperature and rainbow gravity parameters, the required mass scale $M_{B}$ is shifted upward by approximately six orders of magnitude, now residing in the ${10}^{13}GeV$ to ${10}^{14}GeV$ regime. Despite this dramatic increase in the absolute magnitude of $M_{B}$, the qualitative behavior remains consistent: $M_{B}$ decreases as $N_{D}$ increases, and the narrow viable band constrained by the observational uncertainties confirms the robustness of the gravitational baryogenesis mechanism across both examined regimes.

In Table 5.2, we present several representative sets of model parameters for the intermediate reheating scenario, chosen across different ranges of the dimensionless parameter $Z$ to obtain baryon-to-entropy ratios consistent with the observation.

\begin{center}\label{tabl2}
\begin{tabular}[t]{cccccc}
\hline
\multicolumn{5}{c}{Table 5.2: Evaluation of the model's parameters in the intermediate reheating era} \\
\hline
~~~~~~~~~~~~$n$~~~~~~~~~~~~ & ~~~~~~$2$~~~~~~ & ~~~~~~$2$~~~~~~ & ~~~~~~$2$~~~~~~&  \\
\hline
$\alpha M_p^2$  & $10^{11}$ & $10^{14}$ & $10^{19}$& \\
\hline
$M_B/M_p$ & $10^{-11}$ & $10^{-7}$ & $10^{-11}$& \\
\hline
$M_\star/M_p$ & $10^{-3}$ & $10^{-3}$ & $10^{-3}$& \\
\hline
$T_{i}/M_p$ &  $10^{-3}$ & $10^{-3}$ & $10^{-3}$& \\
\hline
$T_{D}/M_p$ & $4.23\times10^{-11}$ & $9.48\times10^{-8}$ & $3.53\times10^{-11}$&  \\
\hline
$N_D$ & $3$ & $2$ & $2$&  \\
\hline
$Z$ & $1.86\times10^{-6}$ & $0.58$ & $960$&  \\
\hline
$Y_{B}$ & $1.67\times10^{-10}$ & $2.39\times10^{-10}$ & $2.03\times10^{-10}$&  \\
\hline
\end{tabular}
\end{center}

In all cases, we fix $n=2$, while varying $\alpha$, $M_B$, and the characteristic scale $M_\star$, together with the initial temperature $T_i$ and the number of e-folds $N_D$. The resulting decoupling temperatures $T_D$, and values of $Z$ are then reported for each parameter set. As shown in the table, the resulting baryon asymmetry $Y_B$ ranges from $1.54\times10^{-9}$ to $2.39\times10^{-10}$, demonstrating that suitable choices of the model parameters can yield values compatible with the observationally inferred baryon asymmetry. These examples also illustrate that acceptable baryogenesis can be realized over a broad range of $Z$, spanning both $Z\ll1$ and $Z\gg1$.

\section{Discussion and Outlook}
\label{sec:discussion}

In this work, we investigated gravitational baryogenesis in regularized
four-dimensional Einstein--Gauss--Bonnet (4D EGB) cosmology within an
interacting two-fluid framework consisting of an oscillating scalar field and
a radiation bath. We derived general expressions for the time derivative of
the Ricci scalar, $\dot{R}$, and the resulting baryon-to-entropy ratio,
considering both scalar-field-dominated and radiation-dominated epochs. Our
results demonstrate that two complementary mechanisms result in a
non-vanishing $\dot{R}$: higher-curvature Gauss--Bonnet corrections and the
time variation of the effective equation-of-state parameter induced by energy
transfer between the two components. In particular, unlike standard General
Relativity, the present framework allows gravitational baryogenesis even
during a purely radiation-dominated epoch.

We obtained analytical expressions for the baryon asymmetry in both weak and
strong Gauss--Bonnet coupling regimes and incorporated the entropy dilution associated with scalar-field decay. We also introduced a smooth parametrization of the effective equation of state to describe the intermediate transition from scalar-field domination to radiation domination. Our numerical results show that the generated baryon-to-entropy ratio can reach the observed order of magnitude, $Y_B\sim10^{-10}$, for suitable choices of the model parameters.
Furthermore, the dependence of the asymmetry on the Gauss--Bonnet coupling is
sensitive to the cosmological regime: it increases with $\alpha$ in certain
weak Gauss–Bonnet correction regimes, decreases in the  Gauss--Bonnet-dominated limits, and exhibits a non-monotonic behavior during the intermediate transition. These findings highlight the importance of both modified gravitational dynamics and the thermal history of the early Universe in gravitational baryogenesis.

An important aspect of the present study is the compatibility of the adopted
Gauss--Bonnet coupling parameter with existing observational constraints. In
particular, the observational analysis presented by\cite{Clifton2020} establishes an overall bound of $0\lesssim\hat{\alpha}\lesssim10^{8}\,\mathrm{m}^{2}$ for positive values of the coupling parameter. Using the reduced Planck mass, we convert the benchmark values employed in our numerical analysis into physical units. The largest value considered in our parameter space, $\alpha M_P^{2}=10^{19}$, corresponds to $\alpha\simeq6.57\times10^{-50}\,\mathrm{m}^{2}$. Thus, assuming consistent definitions and normalizations of the coupling parameter in both frameworks, all positive coupling values adopted in our analysis lie well below the aforementioned observational upper bound. Interestingly, despite their small magnitudes in physical units, these coupling values can produce significant modifications to the early-Universe dynamics, as characterized by the dimensionless parameter $Z=\alpha H^{2}$. Indeed, our numerical results show that $Z$ can become much larger than unity in the  Gauss--Bonnet-dominated regime, demonstrating that substantial Gauss--Bonnet corrections can influence the cosmic expansion while the coupling parameter remains below the cited observational upper bound.

Several directions remain open for future
investigation. A more comprehensive analysis combining the present parameter
space with independent cosmological and theoretical constraints, particularly
those arising from Big Bang nucleosynthesis (BBN), cosmic microwave
background (CMB) observations, and the stability of cosmological solutions,
would provide a stronger assessment of the viability of the model.

\end{document}